\documentclass[11pt,letterpaper]{article}

\usepackage[margin=1in]{geometry}
\usepackage[T1]{fontenc}
\usepackage[utf8]{inputenc}
\usepackage{amsmath,amssymb,amsthm}
\IfFileExists{tgpagella.sty}{\usepackage{tgpagella}}{\usepackage{palatino}}
\usepackage{microtype}
\usepackage{xcolor}

\newif\ifhaspseudocode
\IfFileExists{algpseudocode.sty}{\haspseudocodetrue}{\haspseudocodefalse}
\ifhaspseudocode
  \usepackage{algpseudocode}
  \algrenewcommand\algorithmicrequire{\textbf{Input:}}
  \algrenewcommand\algorithmicensure{\textbf{Output:}}
\else
  \newcounter{pseudoline}
  \newlength{\pseudodepth}
  \newenvironment{algorithmic}[1][]{%
    \setlength{\pseudodepth}{0pt}%
    \begin{list}{\footnotesize\arabic{pseudoline}:}{%
      \usecounter{pseudoline}\setlength{\leftmargin}{1.9em}%
      \setlength{\labelwidth}{1.45em}\setlength{\labelsep}{.45em}%
      \setlength{\itemsep}{0pt}\setlength{\parsep}{0pt}%
      \setlength{\topsep}{.5ex}\setlength{\partopsep}{0pt}}%
  }{\end{list}}
  \newcommand{\Require}{\item[]\hspace*{-1.9em}\textbf{Input:}\enspace}
  \newcommand{\Ensure}{\item[]\hspace*{-1.9em}\textbf{Output:}\enspace}
  \newcommand{\State}{\item\hspace*{\pseudodepth}\ignorespaces}
  \newcommand{\Return}{\textbf{return}\space}
  \newcommand{\StartBlock}[3]{\State\textbf{#1} #2 \textbf{#3}\addtolength{\pseudodepth}{1.5em}}
  \newcommand{\EndBlock}[1]{\addtolength{\pseudodepth}{-1.5em}\State\textbf{end #1}}
  \newcommand{\For}[1]{\StartBlock{for}{#1}{do}}
  \newcommand{\EndFor}{\EndBlock{for}}
  \newcommand{\While}[1]{\StartBlock{while}{#1}{do}}
  \newcommand{\EndWhile}{\EndBlock{while}}
  \newcommand{\If}[1]{\StartBlock{if}{#1}{then}}
  \newcommand{\EndIf}{\EndBlock{if}}
\fi
\definecolor{linkblue}{RGB}{27,63,125}
\usepackage[colorlinks=true,allcolors=linkblue,
  pdftitle={Approximation algorithms for fair independent set and scheduling with hard constraints},
  pdfauthor={Shankar Balasubramanian, Bala Kalyanasundaram, Mahe Velauthapillai}]{hyperref}
\newcounter{algorithm}
\newenvironment{algorithm}{%
  \begin{figure}[!htb]%
  \noindent\begin{minipage}{\linewidth}
  \refstepcounter{algorithm}\hrule height .6pt\vspace{.6ex}
  \renewcommand{\caption}[1]{%
    \noindent\textbf{Algorithm \thealgorithm.} ##1\par
    \vspace{.5ex}\hrule height .4pt\vspace{.4ex}\small}%
}{%
  \par\vspace{.4ex}\hrule height .6pt\end{minipage}%
  \end{figure}%
}
\newtheorem{theorem}{Theorem}
\newtheorem{lemma}{Lemma}
\newtheorem{fact}{Fact}
\theoremstyle{definition}
\newtheorem{definition}{Definition}

\newcommand{\TwoColumns}{\textnormal{\textsc{TwoColumns}}}
\newcommand{\PowerTwo}{\textnormal{\textsc{Power-Two}}}
\newcommand{\Equal}{\textnormal{\textsc{Equal}}}
\newcommand{\ColorSchedule}{\textnormal{\textsc{ColorSchedule}}}
\newcommand{\FillDeficit}{\textnormal{\textsc{FillDeficit}}}
\newcommand{\FairSchedule}{\textnormal{\textsc{FairSchedule}}}
\newcommand{\ChainLog}{\textnormal{\textsc{ChainLog}}}
\newcommand{\DegCut}{\textnormal{\textsc{DegCut}}}
\newcommand{\Cut}{\textnormal{\textsc{Cut}}}
\newcommand{\Fix}{\textnormal{\textsc{Fix}}}
\newcommand{\LP}{\mathrm{LP}}
\newcommand{\Reduce}{\textnormal{\textsc{Reduce}}}
\title{Achieving fairness with hard constraints in scheduling, matching, and matroid intersection}

\author{
  Shankar Balasubramanian\thanks{
    Walter Burke Institute for Theoretical Physics and
    Institute for Quantum Information and Matter,
    California Institute of Technology,
    Pasadena, CA 91125, USA
  }
  \and
  Bala Kalyanasundaram\thanks{
    Department of Computer Science,
    Georgetown University,
    Washington, DC 20057, USA
  }
  \and
  Mahe Velauthapillai\thanks{
    Department of Computer Science,
    Georgetown University,
    Washington, DC 20057, USA
  }
}

\date{\today}

\begin{document}

\maketitle

\begin{abstract}
\noindent
We show that fairness can be achieved in deterministic polynomial time for the following settings:
\begin{enumerate}
\item Given an $r \times s$ matrix whose entries are symbols $u \in [n]$, permute entries in each row so that symbol $u$ occurs
at least $C_{uk}$ times in column $k$, for all $u$ and $k$.
If $C_{uk}$ is achievable, our algorithm provides a permutation that meets all requirements within additive error $O(\log rs)$.
We generalize to the case where symbols have different weights in $(0,1]$.

\item Consider a bipartite multigraph $G=(U,V,E)$ whose edges are colored and assigned weights in $[0,1]$. If a fractional $b$-matching is feasible, our algorithm provides
a $b$-matching where the weight of each color falls short of its
fractional weight by $O(\log |E|)$.

\item We obtain the same guarantee when rounding a fractional common
independent set of two matroids on a colored edge set $E$.
\end{enumerate}

\noindent
The key idea is a new rounding procedure for finding a fair independent
set in a collection of disjoint even cycles.
\end{abstract}

\section{Introduction}\label{sec:intro}

Many natural problems can be formulated as satisfying a set of combinatorial constraints, where some of the constraints must be exactly enforced, while others are allowed some slack. In this paper, we consider the following problem and its generalizations.

Let $M$ be an $r\times s$ matrix whose entries are in $\{1,\ldots,n\}$. We are allowed to permute the entries within each row of $M$. The permutation may differ from row to row. We call the new matrix $M'$. Given nonnegative integers $C_{uk}$, is there an $M'$ such that $u$ occurs at least $C_{uk}$ times in column $k$, for all $u$ and $k$? Assuming that such an $M'$ exists, how close can we come to satisfying these requirements in polynomial time?  In the weighted version, each occurrence of a symbol has a weight in $(0,1]$, which is permuted along with the symbol. In this case, $C_{uk}$ specifies a lower bound on the total weight of occurrences of $u$ in column $k$.

One motivation for this problem comes from scheduling. Imagine a schedule for processing $n$ jobs on $s$ {\em identical} resources over $t$ time units. At any time, a job may be using several resources. Kalyanasundaram and Velauthapillai~\cite{2004-KV} considered the problem of downsizing a schedule by one resource which is equivalent to the case where for each job $u$, $C_{uk}$ are equal for all $k$. We generalize this by assuming that the $s$ resources are different and that each job $u$ requires at least $C_{uk}$ from the resource $k$, which need not be the same for all $k$.
In the matrix formulation, the rows correspond to time units, and the columns to resources. Permuting a row preserves the number of resources used by each job at that time.  The analogue of the weighted version allows the utility of processing a job to vary over time.

Another motivation is to view this problem as a discrepancy problem with hard constraints. In the unweighted case, if $\sum_u C_{uk}=r$ for each $k$, all lower bounds must hold with equality. In the discrepancy literature this is known as multicolor discrete tomography, which is the problem of reconstructing a matrix from its horizontal and vertical projections. Even for $n=3$, the decision problem is NP-hard~\cite{durr12}.  If we want an approximation algorithm, we can obtain a fractional assignment by solving a linear program and rounding the resulting assignment.  However, this generally fails to satisfy the hard zero error requirement on the total symbol weight along rows.  Thus, we require a different kind of rounding procedure.

In this paper, we give a polynomial time algorithm that outputs an assignment obeying the hard constraints and allowing one-sided additive error $O(\log rs)$ for the soft ones.  More importantly, this rounding procedure appears to be broadly applicable.  One application is a colored version of bipartite $b$-matchings. Suppose that each edge of a bipartite graph is given a color and weight. Given a fractional matching, can we find a $b$-matching that approximately preserves the total weight of each color?  Additionally, since a bipartite matching is a common independent set of two partition matroids, another application is to construct a polynomial time algorithm for finding an intersection of two arbitrary matroids that approximately preserves the weight for each color in a fractional assignment.

\subsection{Main results}\label{sec:results}

Let $m=rs$. Write $L_u(M)$ for the total weight of the occurrences of $u$ in $M$ and $M'_k$ for the $k$th column of $M'$. We give all other notation and definitions in Section~\ref{sec:notation}.

In Section~\ref{sec:equal}, we consider the case where $C_{uk}=C_u$ for all $k$. Since $C_u\leq L_u(M)/s$ is necessary for feasibility, it suffices to distribute the weight of each job as equally as possible among the $s$ resources. In Section~\ref{sec:divide}, we give an elementary divide and conquer algorithm with additive error at most five and running time $O(m\log^3 m)$. In Section~\ref{sec:color}, we give a different algorithm that uses an optimal bipartite edge coloring algorithm~\cite{cole1999edge} as a black box and achieves an additive error of $1-1/s$ in $O(m\log m)$ time.  Although this algorithm is more efficient, the divide and conquer algorithm exposes a different structure in the problem that we believe will be of independent interest.

Our main result for the general case is considered in Section~\ref{sec:general}, and its extensions in Section~\ref{sec:extensions}. When the requirements $C_{uk}$ are arbitrary, we provide a polynomial time algorithm that meet all the requirements simultaneously up to a logarithmic additive error.

\begin{theorem}\label{thm:general}
Given $M$ and $C$, if the linear program $\LP(M,C)$ of Section~\ref{sec:reduction} is feasible, \FairSchedule\ constructs a matrix $M'$ in deterministic polynomial time such that each row of $M'$ is a permutation of the corresponding row of $M$ and
\begin{equation}
    L_u(M'_k)\geq C_{uk}-O(\log m)\qquad\forall u, k.
\end{equation}
\end{theorem}

The high level proof is as follows. In Section~\ref{sec:reduction}, we reduce the problem of rounding a fractional assignment to that of finding a \emph{fair independent set} in a collection of disjoint even cycles. The algorithm starts by solving the LP and multiplying the corresponding assignment by a large power of two. After an initial rounding, the algorithm iteratively divides by two and rounds each half-integer to one of its nearest integers. At each iteration, we can arrange the half-integer entries on disjoint even cycles so that alternating between rounding up and rounding down around each cycle preserves the hard constraints exactly. However, this leaves us with only two choices for rounding each cycle.

Our key observation is that we can afford considerably more flexibility in the rounding procedure. In particular, we can round up the entries corresponding to \emph{any independent set} of these cycles and round down the remaining half-integer entries. This procedure may introduce deficits in the hard constraints, but these can subsequently be eliminated by a simple greedy procedure. It therefore suffices to find an independent set that approximately preserves half the total weight of each color across all the cycles. The following lemma, proved in Section~\ref{sec:fair}, enables us to choose such an independent set.

\begin{lemma}\label{thm:fair}
Let $G=(V,E)$ be a disjoint union of even cycles on $N$ vertices. Each vertex $v$ has a color and a weight $w(v)\in[0,1]$. Suppose each cycle contains at most one vertex of any given color. Then in deterministic polynomial time we can find an independent set $I$ such that, for every color $c$,
\begin{equation}
    \sum_{v\in I\cap V_c}w(v) \ \geq\ \frac12\sum_{v\in V_c}w(v)-O(\log N),
\end{equation}
where $V_c$ denotes the set of vertices of color $c$.
\end{lemma}

This lemma is at the heart of our results.  For our application, at most two vertices of any cycle correspond to a given pair $(u,k)$. Thus it suffices to use the same two colors for $(u,k)$ on all the cycles.  In Appendix~\ref{app:repeated}, we relax this lemma to the case when cycles can have more than one vertex of a given color.

In Section~\ref{sec:extensions}, we generalize the rounding procedure to bipartite b-matchings and to the intersection of two matroids, which broadens its applicability.  For bipartite b-matchings, let $E$ be a set of $N\geq 1$ edges that is partitioned into subsets $E_c$ corresponding to color $c$. Edges $e \in E$ are assigned weights $w_e\in[0,1]$.  Call $x_e \in [0,1]$ the fractional assignment of $e$. For $S\subseteq E$, define
\begin{equation}
    x(S)=\sum_{e\in S}x_e,\hspace{0.5cm}
    W_c(x)=\sum_{e\in E_c}w_e x_e,\hspace{0.5cm}
    W_c(S)=\sum_{e\in S\cap E_c}w_e.
\end{equation}

Using the extension of Lemma~\ref{thm:fair} from App.~\ref{app:repeated}, we prove the following theorem in Section~\ref{sec:matchround}:

\begin{theorem}\label{thm:bipartite}
Let $G=(U,V,E)$ be a bipartite multigraph. For each vertex $v \in U \cup V$, define $\delta(v)$ to be the set of edges incident to $v$. Given a fractional assignment $x_e$ satisfying
\begin{equation}
x(\delta(v)) \leq b_v \qquad \forall v \in U \cup V
\end{equation}
for nonnegative integers $b_v$, we can find in deterministic polynomial time a set $F$ of edges such that $\forall v$, $|F\cap\delta(v)|\leq b_v$, and
\begin{equation}
    0\leq W_c(x)-W_c(F)\leq O(\log N)\qquad \forall c.
\end{equation}
\end{theorem}

Note that $F$ corresponds to a matching when $b_v=1$ for all $v$. The sets $\{\delta(v): v \in U\}$ partition $E$, and the constraints $|F \cap \delta(v)| \leq b_v$ define a partition matroid on $E$.  A second partition matroid can be defined by replacing $U$ with $V$.  Thus, a bipartite matching is simply the common independent set of the two partition matroids. In Section~\ref{sec:matroids}, we show that the same asymptotic error bound can be achieved when the partition matroids are replaced by general matroids.  Our result is an algorithm that only requires a polynomial number of queries to an independence oracle of the matroid (which is polynomially equivalent to calls to a rank oracle, which the theorems are stated for).  Efficient white box implementations of these oracles are known for linear, transversal, graphic, and partition matroids.

\begin{theorem}\label{thm:matroids}
Let $\mathcal M_1$ and $\mathcal M_2$ be matroids on $E$ with rank functions $r_1$ and $r_2$. Given $x\geq0$ satisfying
\begin{equation}
    x(S)\leq r_i(S),\qquad S\subseteq E
\end{equation}
for $i = 1,2$, we can find, in a polynomial number of calls to a rank oracle, a common independent set $I$ with
\begin{equation}
    0\leq W_c(x)-W_c(I)\leq O(\log(N))\qquad\text{for every color }c.
\end{equation}
\end{theorem}

We prove Theorem~\ref{thm:matroids} by reducing the problem to an instance of Theorem~\ref{thm:bipartite} on a graph of maximum degree two.

\subsection{Related work}\label{sec:related}

For $C_{uk}=C_u$, Section~\ref{sec:divide} extends the ideas from ~\cite{2004-KV}) to arbitrary $s$, using the two-column procedure of Kalyanasundaram and Velauthapillai~\cite{2004-KV} for downsizing schedules. For equal requirements, equitable edge coloring~\cite{de1971equitable} suffices in the unweighted case. In Section~\ref{sec:color} we order each job's occurrences by nonincreasing weight and balance every prefix by edge coloring a bipartite multigraph~\cite{schrijver1998bipartite,cole1999edge}.  To our knowledge, neither algorithm has appeared explicitly for the weighted problem when $s$ is arbitrary.

For a review on discrepancy, we direct the reader to Matou\v{s}ek~\cite{matousek99}.  The unweighted problem where all constraints are hard is equivalent to multicolor discrete tomography~\cite{durr12}, and De Werra et al.~\cite{de2008use} discuss its relation to a different class of scheduling problems. Doerr and Srivastav~\cite{doerr2003multicolour} introduce multicolor discrepancy and extend the Beck-Fiala~\cite{beck81} rounding theorem to this setting. Doerr~\cite{doerr07} extended Beck-Fiala to accommodate hard cardinality constraints on pairwise disjoint sets of variables. Kir\'aly, Lau, and Singh~\cite[Theorem~1]{kls12} obtained a more general result where hard constraints enforce that the selected elements form a basis of a matroid. Their results do not apply to our scheduling problem because our hard constraints are not pairwise disjoint. 

Our reduction to a fair independent set is similar at a conceptual level to the ``round one binary digit at a time'' idea of Lov\'asz, Spencer and Vesztergombi~\cite{lovasz86} and the  alternating rounding on cycles used in Gandhi et al.~\cite{gandhi06}, but is otherwise very different.  During the final stages of this work, Cherniavskii et al.~\cite[Appendix~B, Theorem~15]{cherniavskii26} independently appeared, and provided a rounding procedure for discrepancy with hard constraints.  For our setting, after mapping the problem to studying disjoint cycles, their rounding procedure ``rounds up'' every other vertex in each cycle and ``rounds down'' all others. Using their rounding scheme and applying Beck-Fiala~\cite{beck81} gives a two-sided error of $O(s)$. Our one-sided error, $O(\log m)$, is stronger when $s$ is large because of our observation that it suffices to round up on an independent set.

The literature on the fair independent set problem focuses mainly on existence results. For a single unweighted cycle Ref.~\cite{aharoni17} showed that there exists an independent set containing at least $|V_c|/2-1$ vertices of each color $c$ (a related result on paths is Ref.~\cite{alishahi17}). Ref.~\cite{haviv21} argues that it is PPA-complete to find such an independent set.  The closest comparison to our logarithmic error approximation algorithm is Alon and Graur~\cite[Theorem~1]{alongraur21}.  Given a necklace of $n$ beads of $k$ possible colors (with $m_i$ beads of color $i$), they provide a polynomial time algorithm for cutting the necklace into $O(k \log (\max_i m_i))$ intervals and distributing the intervals to two parties so that each party receives either $\lfloor m_i/2 \rfloor$ or $\lceil m_i/2 \rceil$ beads of color $i$.  In particular, they cannot guarantee at most $O(\log n)$ cuts next to beads of color $i$ for all $i$, which is closer to what we achieve.

Beyond the scheduling application, Aharoni et al.~\cite{abkz17} considered the problem of fairly representing each color in a common independent set of two matroids. Suppose that in each matroid the ground set can be covered by $q$ independent sets. They conjectured that there is a common independent set containing at least $|E_c|/q-1$ elements of each color $c$. Since $x_e=1/q$ is a feasible fractional solution, our Theorem~\ref{thm:matroids} gives a polynomial time algorithm with logarithmic additive error for this problem, and can be generalized to allow arbitrary fractional solutions and weights.  Recently, B\'erczi et al.~\cite[Theorem~10]{berczi26} obtained a weighted generalization of the result of Kir\'aly, Lau, and Singh.

Another related problem studied in the literature is finding a maximum weight matching subject to $k$ additional linear inequalities that are called budget constraints. Chekuri, Vondr\'ak and Zenklusen~\cite{cvz11} gave randomized approximation schemes for budgeted matching and matroid intersection for fixed $k$. Grandoni et al.~\cite{grsz14} gave a deterministic rounding algorithm for matchings that satisfies all the budgets and incurs an additive loss of $O(k^2)$ in the total weight, assuming edge weights in $[0,1]$.  Our Theorem~\ref{thm:matroids} achieves this with logarithmic additive error for every color.  Two recent AI-driven manuscripts improve these bounds to linear in $k$. The first~\cite{budget26} gives a bound of $7k/3$ for bipartite matching, while the second~\cite{chen26} obtains a bound of $6k+3$ for the intersection of two arbitrary matroids. Both algorithms are deterministic and run in polynomial time for fixed $k$.

To see the connection with our problem, impose a budget constraint of $W_c(x)$ on the total weight of each color $c$.  These results then imply an additive loss of $O(k)$ for each color, where $k$ is the number of colors. Our result obtains an additive loss of $O(\log N)$ for each color in deterministic polynomial time, even when the number of colors is unrestricted.

\subsection{Future directions}\label{sec:questions}

The principal open question concerns whether we can improve the logarithmic error guarantee to a sublogarithmic or constant.  One direction is to prove that it is NP-hard or PPA-hard to achieve $O(1)$ error.  Alternatively, by the reduction in Section~\ref{sec:reduction}, a polynomial time algorithm giving constant additive error in Lemma~\ref{thm:fair} would give such an algorithm for scheduling.

One could also ask whether the logarithmic additive error in our results is inherent to the fractional relaxation method.  Given a promise that $C$ can be achieved with error $0$ or error $\geq 3$, we provide an algorithm in Appendix~\ref{app:decalg} that distinguishes the two cases in polynomial time by checking feasibility of the fractional LP.  We wonder if similar results can be found bipartite $b$-matchings and the intersection of two matroids.

In the equal case, the additive error $1-1/s$ is optimal, but is the $O(m\log m)$ runtime also optimal?

Finally, we can consider a few extensions.  Suppose, the resources can be partitioned into a small number of classes such that the requirement of each job is the same within each class. How do the runtime and the error depend on the number of classes? We can also consider higher-dimensional arrays or lattices with projections in several directions. If we require some projections to be satisfied exactly, what is the corresponding tradeoff in error for the remaining projections?  Additionally, for the $b$-matching problems, can we generalize the result beyond bipartite graphs?  What error can be achieved in polynomial time for the intersection of 3 or more matroids?

\section{Notation and background}\label{sec:notation}

In this section, we describe some common notation that we use throughout the paper, and we provide some elementary facts and properties of matroids.

For a positive integer $n$, let $[n]=\{1,\ldots,n\}$. Let $M$ be an $r\times s$ matrix with $m=rs$ entries. We denote an entry in row $j$ and column $i$ by $M_{ji}=(u_{ji},w_{ji})$, where $u_{ji}\in[n]$ and $w_{ji}\in(0,1]$. Throughout the text, we use the words ``symbol'' and ``job'' interchangeably to refer to $u_{ji}$. In the unweighted case $w_{ji}=1$ for all $j$ and $i$.

Given a matrix $M$, we say that a matrix $M'$ is \emph{isomorphic} to $M$ if each row of $M'$ is a permutation of the corresponding row of $M$. For any matrix $A$ of pairs, $L_u(A)$ denotes the sum of the second coordinates of all entries of the form $(u,\cdot)$ in $A$. Furthermore, $L_u(M'_k)$ denotes the total weight of symbol $u$ in column $k$ of $M'$. We say that $C$ is \emph{achievable} if there exists a matrix $M'$ isomorphic to $M$ such that
\begin{equation}
    L_u(M'_k)\geq C_{uk}\qquad\text{for all }u\in[n],\ k\in[s].
\end{equation}
Our goal is to find an isomorphic matrix for which the error in satisfying each of these inequalities is small.

We provide basic definitions of bipartite matching.  Consider a bipartite graph $G=(U,V,E)$ where $U$ and $v$ are the two partitions. A \emph{matching} is a set of edges where no two edges share a common endpoint.  A matching is perfect if each vertex is an endpoint of one of the edges in the matching. We can relax the notion of a matching to a \emph{$b$-matching} if we allow up to $b_v$ edges incident at vertex $v$.  If each edge is assigned a variable $x_e \in \{0,1\}$ corresponding to whether it is in the matching, a \emph{fractional $b$-matching} relaxes these variables to be in $[0,1]$. In a multigraph, we may have more than one edge between a pair of nodes. In section \ref{sec:matchround}, we consider edge colored bipartite b-matching on a multigraph.

Finally, we provide basic definitions and properties of matroids.  A matroid $\mathcal M$ on set $E$ specifies a nonempty family of subsets of $E$ that are called \emph{independent sets}. Every subset of an independent set is independent. Additionally, if $I$ and $J$ are independent and $|I|<|J|$, then $I\cup\{e\}$ is independent for some $e\in J\setminus I$. The \emph{rank} $r(S)$ of $S \subseteq E$ is the maximum size of an independent subset of $S$. Thus $S$ is independent if and only if $r(S)=|S|$. A \emph{loop} is any element $e$ with $r(\{e\})=0$. In this paper, our algorithms will be defined relative to a rank oracle, which is a black box function returning $r(S)$ given $S$.  This is a standard assumption, and there is a large and natural class of matroids whose rank oracles can be efficiently implemented.

As an example of a matroid, consider the bipartite graph $G = (U,V,E)$ and partition $E$ into parts and specify an upper bound on the number of elements that can be selected from each part. The sets obeying these bounds are the independent sets of a \emph{partition matroid}. For instance, partition $E$ into sets $E_v$ corresponding to edges incident to vertex $v \in U$.   One matroid can be defined by specifying sets with at most $\min(b_v,|S\cap\delta(v)|)$ edges from $E_v$. For this matroid, the rank function is
\begin{equation}
r_U(S)=\sum_{v\in U}\min(b_v,|S\cap\delta(v)|).
\end{equation}
We can define another matroid with $U$ replaced by $V$. Thus, a $b$-matching is simply the common independent set of these two matroids. The inequalities in Theorem~\ref{thm:bipartite} also give $x(S)\leq r_U(S)$ and $x(S)\leq r_V(S)$ for every $S\subseteq E$.

For matroid $\mathcal{M}$, we call a vector $p\geq 0$ \emph{feasible} if $p(S)\leq r(S)$ for every $S\subseteq E$. A set $S$ is \emph{tight} if equality holds. In particular, $p_e\leq 1$, and $p_e=0$ for a loop.

Additionally, in this paper, we invoke the submodularity of the rank function:
\begin{equation}
r(S\cap T)+r(S\cup T)\leq r(S)+r(T).
\end{equation}
An elementary proof is as follows.  Consider the largest independent subset $I$ of $S \cap T$ and extend it to a largest independent set of $S$.  Then, extend it to a largest independent set of $S \cup T$ by adding some set $J \in T \setminus S$.  Therefore, $r(S\cap T)+r(S\cup T) - r(S)$ is the same as $|J| + |I|$.  Note that $I \cap J = \varnothing$, $I \cup J \subseteq T$, and $I \cup J$ is independent because it is a subset of the largest independent set of $S \cup T$.  This means that $r(T) \geq |I \cup J| = |I| + |J| = r(S\cap T)+r(S\cup T) - r(S)$.

Finally, we provide a few more definitions.  The \emph{restriction} $\mathcal M|S$ is defined to keep just the elements of $S$ and their independent sets. Restricting $\mathcal M$ to $E\setminus S$ is equivalent to deleting the set $S$. The \emph{contraction} $\mathcal M/S$ is the matroid on $E\setminus S$ with rank function
\begin{equation}
 r_{\mathcal M/S}(T)=r(S\cup T)-r(S), \qquad T\subseteq E\setminus S.
\end{equation}
For example, consider a nonloop element $e$. The set $T\cup\{e\}$ is independent in $\mathcal M$ precisely when $T$ is independent in $\mathcal M/\{e\}$, for all $T\subseteq E\setminus\{e\}$.  A matroid obtained by deletions and contractions is called a \emph{minor}.

\section{All resources are equal for each job}\label{sec:equal}

The reader should skip this section if they are interested in the general case.  In this section, we consider the equal case when $C_{uk}=C_u$ for all $k\in[s]$.  Since feasibility implies $L_u(M)\geq sC_u$, it suffices to distribute the total weight of each job as equally as possible among the $s$ resources. We provide two algorithms: a divide and conquer algorithm, and a graph algorithm.  Both work in the weighted case, and neither algorithm needs the $C_u$'s as part of the input.

\subsection{Divide and conquer algorithm in \texorpdfstring{$O(m\log^3 m)$}{O(m log³ m)} time}\label{sec:divide}

The first algorithm reduces the problem to the case of two resources. When $s$ is a power of two, we divide the resources into two equal sets at each level of the recursion. For general $s$, we use the algorithm for powers of two on overlapping sets of columns.

\begin{theorem}\label{thm:equal}
Given $M$, the divide and conquer algorithm \Equal\ constructs a matrix $M'$ isomorphic to $M$ in $O(m\log^3 m)$ time such that, for all $u$ and $k$,
\begin{equation}
    \left|L_u(M'_k)-\frac{1}{s}L_u(M)\right|\leq 5.
\end{equation}
If $s$ is a power of two, the bound is $1-1/s$ and the running time is $O(m\log^2 m)$.
\end{theorem}

Consider a schedule matrix $S$ with $r$ rows and $k$ columns. The rows correspond to time units and the columns to identical resources. In an entry $(a,b)$ of $S$, $a$ denotes one of the $n$ jobs and $b$ the utility of processing that job at that time. Initially $S=M$ and $k=s$. We use $k$ for the number of resources in the schedule under consideration, since this number changes in the recursive calls.

\begin{definition}
Given an $(r,k)$-schedule matrix $S$, we denote by $S(i,j)$ the entry in the $i$th row and $j$th column. For $1\leq i\leq j\leq k$, we define $S_{i,j}$ to be the submatrix of $S$ containing columns $i$ through $j$. We use $S_i$ to denote just the $i$th column.
\end{definition}

Let $S=S^{(0)}$. We will construct a sequence of matrices $S^{(i)}$ isomorphic to $S$ and denote the final schedule by $T=S^{(\infty)}$. Thus $L_a(S_{i,j}^{(\ell)})$ is the sum of the $b$'s from the pairs $(a,b)$ in columns $i$ through $j$ of $S^{(\ell)}$. Given $S$, the goal of our algorithm is to construct $T$ such that, for all $a$ and $i$,
\begin{equation}\label{eq:b1}
 \frac{1}{k}L_a(S)-5\ \leq\ L_a(T_i)\ \leq\ \frac{1}{k}L_a(S)+5.
\end{equation}

We now introduce the operators $\circ$ and $\star$ to represent columnwise and rowwise concatenation of schedule matrices.

\begin{definition}
Given two schedule matrices $S$ and $T$ with $r$ rows and $k$ and $k'$ columns, respectively, we use $S\circ T$ to denote the $(r,k+k')$-matrix whose first $k$ columns are from $S$ and whose last $k'$ columns are from $T$. Similarly, if $S$ and $T$ have $k$ columns and $r$ and $r'$ rows, respectively, $S\star T$ denotes the $(r+r',k)$-matrix whose first $r$ rows are from $S$ and whose last $r'$ rows are from $T$.
\end{definition}

We first consider the case where the number of resources $k$ is a power of two. We apply the two-column procedure of Kalyanasundaram and Velauthapillai~\cite{2004-KV} and call it \TwoColumns. We include the argument for completeness.

\begin{lemma}\label{b2to1}
Given an $(r,2)$-schedule $S$, \TwoColumns$(S)$ returns an isomorphic schedule $T$ in $O(r\log r)$ time such that, for all $a$ and $i=1,2$,
\begin{equation}
    \frac12 L_a(S)-\frac12\ \leq\ L_a(T_i)\ \leq\ \frac12 L_a(S)+\frac12.
\end{equation}
\end{lemma}
\begin{proof}
Construct a graph with a node for each entry of $S$. Join the two nodes corresponding to entries in the same row. Next, for each job $a$, sort the pairs $(a,b)$ in nonincreasing order of $b$. Join the first node in this order to the second, the third to the fourth, and so on. If the number of occurrences of $a$ is odd, the last node is left unpaired in this step.

Each of the two sets of edges is a matching. Hence every component is a path or an even cycle, since the edges of the two matchings alternate. This includes the case of two parallel edges. Color the nodes alternately $1$ and $2$ along each path and cycle. Place the entry corresponding to a node of color $i$ in column $i$ of its row. Since the two nodes corresponding to each row have different colors, $T$ is isomorphic to $S$.

For a fixed job $a$, let $b_1\geq b_2\geq\cdots$ be the utilities in the above order. Append a zero if there is an unpaired occurrence. Since the two members of each pair are in different columns,
\begin{equation}
    |L_a(T_1)-L_a(T_2)|\leq (b_1-b_2)+(b_3-b_4)+\cdots \leq b_1\leq 1.
\end{equation}
The result follows since $L_a(T_1)+L_a(T_2)=L_a(S)$. Sorting takes $O(r\log r)$ time and the remaining steps take linear time.
\end{proof}

Let $k=2^\ell\geq 2$. We stack consecutive pairs of columns of $S$ to form the matrix
\begin{equation}
    B=S_{1,2}\star S_{3,4}\star\cdots\star S_{k-1,k}.
\end{equation}
Observe that $B$ has exactly two columns and $rk/2$ rows. We apply \TwoColumns\ once to $B$. Applying it separately to each $S_{2i-1,2i}$ could give us an error of $1/2$ for each pair of columns.

Let $D=D_1\circ D_2$ be the result of applying \TwoColumns\ to $B$. For $j=1,2$, we divide $D_j$ into $k/2$ consecutive blocks $D_j(1),D_j(2),\ldots,D_j(k/2)$ of $r$ rows each.

\begin{algorithm}
\caption{\PowerTwo$(S)$}\label{alg:power}
\begin{algorithmic}[1]
\Require An $(r,k)$-schedule $S$ where $k=2^\ell$.
\Ensure A schedule $T$ isomorphic to $S$ satisfying~\eqref{eq:power}.
\If{$k=1$}
    \State \Return $S$
\EndIf
\If{$k=2$}
    \State \Return \TwoColumns$(S)$
\EndIf
\State $B\gets S_{1,2}\star S_{3,4}\star\cdots\star S_{k-1,k}$
\State $D\gets{}$ \TwoColumns$(B)$
\State Break each of $D_1$ and $D_2$ into $k/2$ blocks of $r$ rows as above.
\State $E\gets D_1(1)\circ D_1(2)\circ\cdots\circ D_1(k/2)$
\State $F\gets{}$ \PowerTwo$(E)$
\State $G\gets D_2(1)\circ D_2(2)\circ\cdots\circ D_2(k/2)$
\State $H\gets{}$ \PowerTwo$(G)$
\State $T\gets F\circ H$
\State \Return $T$
\end{algorithmic}
\end{algorithm}

\begin{lemma}\label{onepower}
Let $k=2^\ell$. Given an $(r,k)$-schedule $S$, \PowerTwo$(S)$ returns an isomorphic schedule $T$ such that, for all $a$ and $i$,
\begin{equation}\label{eq:power}
 \left|L_a(T_i)-\frac{1}{k}L_a(S)\right| \leq \sum_{z=1}^{\ell}\frac{1}{2^z}=1-\frac1k.
\end{equation}
The running time of the algorithm is $O(rk\log^2(rk))$.
\end{lemma}

\begin{proof}
The proof is by induction on $\ell$. There is nothing to prove for $k=1$, and the base case $\ell=1$ follows from Lemma~\ref{b2to1}.

Applying \TwoColumns\ to $B$ only exchanges entries within the same row of $S$ and within the same pair of columns $2i-1$ and $2i$. Since $L_a(B)=L_a(S)$, we have, for $j=1,2$,
\begin{equation}
    \frac12 L_a(S)-\frac12\leq L_a(D_j) \leq\frac12 L_a(S)+\frac12.
\end{equation}

Notice that the matrices $E$ and $G$ are of the same dimensions and $E\circ G$ is isomorphic to $S$. In fact, row $i$ of $E\circ G$ contains one entry from each pair in row $i$ of $S$ in its first $k/2$ columns and the other entry in its last $k/2$ columns. Furthermore, $L_a(E)=L_a(D_1)$ and $L_a(G)=L_a(D_2)$.

Applying the induction hypothesis to $E$, we have
\begin{equation}
    \left|L_a(F_i)-\frac{1}{2^{\ell-1}}L_a(E)\right| \leq \sum_{z=1}^{\ell-1}\frac{1}{2^z}.
\end{equation}
The difference between $L_a(E)/2^{\ell-1}$ and $L_a(S)/2^\ell$ is at most $1/2^\ell$ by the bound on $L_a(D_1)$. Thus
\begin{equation}
    \left|L_a(F_i)-\frac{1}{k}L_a(S)\right| \leq\sum_{z=1}^{\ell-1}\frac{1}{2^z}+\frac{1}{2^\ell}.
\end{equation}
The same argument applied to $G$ gives the corresponding bound for $H_i$. Since $T=F\circ H$ and $F$ and $H$ are isomorphic to $E$ and $G$, respectively, the result follows.

We now estimate the running time of the algorithm. Let $N=rk$. At each recursive call the two subproblems have $N/2$ entries each, and the call to \TwoColumns\ takes $O(N\log N)$ time. Solving $T(N)\leq 2T(N/2)+O(N\log N)$ gives $T(N)=O(N\log^2 N)$.
\end{proof}

We now consider the case where $k$ is not a power of two. Let $k'$ be the largest power of two strictly smaller than $k$. We first apply \PowerTwo\ to the first $k'$ columns and then to the last $k'$ columns. These two sets of columns have $2k'-k$ columns in common. When $k'$ is only slightly larger than $k/2$, very few columns may be common to the two sets. In this case we apply \PowerTwo\ a third time, to the middle $k'$ columns.

We will first present the algorithm \Equal$(S)$ and then prove the bound in~\eqref{eq:b1}. For convenience, let $d=k-k'$ and $\gamma=\lceil d/2\rceil$. At each step of the $i$th iteration, $S^{(i)}$ denotes the schedule obtained at the end of that step.

\begin{algorithm}
\caption{\Equal$(S)$}\label{alg:equal}
\begin{algorithmic}[1]
\Require An $(r,k)$-schedule $S$.
\Ensure A schedule $T$ isomorphic to $S$ satisfying~\eqref{eq:b1}.
\If{$k$ is a power of two}
    \State \Return \PowerTwo$(S)$
\EndIf
\State Let $k'$ be the largest power of two strictly smaller than $k$.
\State $d\gets k-k'$, \quad $\gamma\gets\lceil d/2\rceil$, \quad $S^{(0)}\gets S$
\State $t\gets\lceil\log(rk)\rceil$
\For{$i=1,\ldots,t+1$}
    \State \emph{Step 1.} $S^{(i)}\gets\PowerTwo(S^{(i-1)}_{1,k'})\circ S^{(i-1)}_{k'+1,k}$
    \State \emph{Step 2.} $S^{(i)}\gets S^{(i)}_{1,d}\circ\PowerTwo(S^{(i)}_{d+1,k})$
    \If{$k'<2k/3$}
        \State \emph{Step 3.} $S^{(i)}\gets S^{(i)}_{1,\gamma}\circ \PowerTwo(S^{(i)}_{\gamma+1,\gamma+k'})\circ S^{(i)}_{\gamma+k'+1,k}$
    \EndIf
\EndFor
\State \Return $S^{(t+1)}$
\end{algorithmic}
\end{algorithm}

To prove Theorem~\ref{thm:equal}, we fix a job $a$ and let $w=L_a(S^{(0)})/k$. Consider the beginning of the $i$th iteration of \Equal$(S)$.

\begin{definition}
We define $\Delta$ such that
\begin{equation}
    L_a(S_{1,k'}^{(i-1)})=k'w-\Delta.
\end{equation}
Note that $\Delta$ can be positive or negative.
\end{definition}

\begin{lemma}\label{one}
After Step~1 of the $i$th iteration, for $1\leq j\leq k'$ we have
\begin{equation}
    w-\frac{\Delta}{k'}-1\ \leq\ L_a(S_j^{(i)})\ \leq\ w-\frac{\Delta}{k'}+1.
\end{equation}
\end{lemma}
\begin{proof}
Since $L_a(S_{1,k'}^{(i-1)})=k'w-\Delta$, the average weight of job $a$ in the first $k'$ columns is $w-\Delta/k'$. The result follows by applying Lemma~\ref{onepower} to these columns.
\end{proof}

\begin{lemma}\label{two}
After Step~2 of the $i$th iteration, for $d+1\leq j\leq k$ we have
\begin{equation}
    \left|L_a(S_j^{(i)})- \left(w+\frac{d}{k'}\frac{\Delta}{k'}\right)\right| \leq 2-\frac{d}{k'}.
\end{equation}
\end{lemma}
\begin{proof}
Since $L_a(S^{(0)})=kw$ and the last $d$ columns do not change during Step~1, at the end of Step~1 we have
\begin{equation}
    L_a(S_{k'+1,k}^{(i)})=L_a(S_{k'+1,k}^{(i-1)})=dw+\Delta.
\end{equation}
Of the last $k'$ columns, the remaining $k'-d$ columns are common to Steps~1 and~2. By Lemma~\ref{one}, at the beginning of Step~2,
\begin{align*}
 L_a(S_{d+1,k}^{(i)}) &=L_a(S_{d+1,k'}^{(i)})+L_a(S_{k'+1,k}^{(i)})\\
  &=(k'-d)\left(w-\frac{\Delta}{k'}\right)+\epsilon+dw+\Delta\\
  &=k'w+\frac{d}{k'}\Delta+\epsilon, \qquad |\epsilon|\leq k'-d.
\end{align*}
Dividing by $k'$ gives the average weight of job $a$ in these columns. By Lemma~\ref{onepower}, the error after Step~2 is at most $1+|\epsilon|/k'\leq 2-d/k'$.
\end{proof}

We could have bounded the error in Lemma~\ref{two} by $2$. We will make use of the term $-d/k'$ when we estimate the error in Step~3.

\begin{lemma}\label{three}
Assume that $k/2<k'<2k/3$. Let
\begin{equation}
    \theta=\frac{\gamma k-d^2}{(k')^2}.
\end{equation}
After Step~3 of the $i$th iteration, for $\gamma+1\leq j\leq\gamma+k'$ we have
\begin{equation}
    \left|L_a(S_j^{(i)})-\left(w+\theta\frac{\Delta}{k'}\right)\right| \leq 2.
\end{equation}
Furthermore, $0\leq\theta\leq\gamma/k'\leq 1/2$.
\end{lemma}
\begin{proof}
At the end of Step~2 of the $i$th iteration, we have a schedule $S^{(i)}$ isomorphic to $S$. Let us first calculate the weight of job $a$ in the columns that do not change during Step~3. Let $\alpha$ be the sum of $L_a(S_j^{(i)})$ for $1\leq j\leq\gamma$ and $\beta$ be the sum for $\gamma+k'+1\leq j\leq k$.

The first $\gamma$ columns did not change during Step~2. The last $d-\gamma$ columns were included in Step~2. Applying Lemmas~\ref{one} and~\ref{two}, respectively, we get
\begin{align*}
 \alpha&=\gamma\left(w-\frac{\Delta}{k'}\right)+\epsilon_\alpha, \qquad |\epsilon_\alpha|\leq\gamma,\\
 \beta&=(d-\gamma)\left(w+\frac{d}{k'}\frac{\Delta}{k'}\right) +\epsilon_\beta, \qquad |\epsilon_\beta|\leq(d-\gamma)\left(2-\frac{d}{k'}\right).
\end{align*}
Since $2-d/k'\geq 1$, the sum of the two errors in absolute value is at most
\begin{equation}
    d\left(2-\frac{d}{k'}\right)=k'-\frac{(k'-d)^2}{k'}\leq k'.
\end{equation}
Substituting for $\alpha$ and $\beta$, we have
\begin{align*}
 L_a(S^{(i)}_{\gamma+1,\gamma+k'}) &=kw-\alpha-\beta\\
    &=k'w+\left(\frac{\gamma}{k'}- \frac{(d-\gamma)d}{(k')^2}\right)\Delta -\epsilon_\alpha-\epsilon_\beta.
\end{align*}
The coefficient of $\Delta$ is $\theta$, since $k=k'+d$. Thus the average weight in these $k'$ columns is within one of $w+\theta\Delta/k'$. Applying Lemma~\ref{onepower} to these columns gives the desired bound.

Finally, $\gamma=\lceil d/2\rceil\geq d-\gamma$. Since $d<k'$, the coefficient of $\Delta$ above is between $0$ and $\gamma/k'$. Also, $k'$ is even, so $\gamma\leq k'/2$.
\end{proof}

We next estimate the total weight of job $a$ in the first $k'$ columns at the end of the $i$th iteration. This will determine the value of $\Delta$ at the beginning of the next iteration.

\begin{lemma}\label{four}
Let $L_a(S^{(i)}_{1,k'})=k'w-\Delta'$ at the end of the $i$th iteration. If $\Delta\geq 0$, we have
\begin{equation}
    -(2k'-1)\leq\Delta'\leq\frac{\Delta}{2}+2k'-1.
\end{equation}
If $\Delta<0$, we have
\begin{equation}
    \frac{\Delta}{2}-(2k'-1)\leq\Delta'\leq 2k'-1.
\end{equation}
\end{lemma}
\begin{proof}
We first consider the two cases depending on whether Step~3 is executed. In each case we keep the coefficient of $\Delta$ in the expression for $L_a(S^{(i)}_{1,k'})$, so that we can use the same calculation for either sign of $\Delta$.

\smallskip\noindent
\emph{Case 1. $k'\geq 2k/3$.} Step~3 is not executed. Of the first $k'$ columns, the first $d$ columns were last changed in Step~1 and the remaining $k'-d$ columns were last changed in Step~2. Combining Lemmas~\ref{one} and~\ref{two}, we get
\begin{align*}
 L_a(S^{(i)}_{1,k'}) &=d\left(w-\frac{\Delta}{k'}\right) +(k'-d)\left(w+\frac{d}{k'}\frac{\Delta}{k'}\right)+\epsilon\\
   &=k'w-\left(\frac{d}{k'}\right)^2\Delta+\epsilon,
\end{align*}
where $|\epsilon|\leq d+2(k'-d)=2k'-d$. Since $1\leq d\leq k'/2$, we have $(d/k')^2\leq 1/4$ and $|\epsilon|\leq 2k'-1$.

\smallskip\noindent
\emph{Case 2. $k/2<k'<2k/3$.} In this case Step~3 is executed. The first $\gamma$ columns were last changed in Step~1. The remaining $k'-\gamma$ columns among the first $k'$ columns were included in Step~3. As per Lemmas~\ref{one} and~\ref{three},
\begin{align*}
 L_a(S^{(i)}_{1,k'}) &=\gamma\left(w-\frac{\Delta}{k'}\right) +(k'-\gamma)\left(w+\theta\frac{\Delta}{k'}\right)+\epsilon\\
   &=k'w-\left(\frac{\gamma}{k'}- \left(1-\frac{\gamma}{k'}\right)\theta\right)\Delta+\epsilon,
\end{align*}
where $|\epsilon|\leq\gamma+2(k'-\gamma)=2k'-\gamma\leq 2k'-1$. By Lemma~\ref{three}, $0\leq\theta\leq\gamma/k'$. It follows that
\begin{equation}
    0\leq \frac{\gamma}{k'}- \left(1-\frac{\gamma}{k'}\right)\theta \leq\frac{\gamma}{k'}\leq\frac12.
\end{equation}

In both cases $\Delta'=\rho\Delta-\epsilon$, where $0\leq\rho\leq1/2$ and $|\epsilon|\leq 2k'-1$. If $\Delta$ is positive, the deficit $\rho\Delta$ is between $0$ and $\Delta/2$. On the other hand, if $\Delta$ is negative, $\rho\Delta$ is between $\Delta/2$ and $0$. Allowing for the error $\epsilon$ gives both bounds in the lemma.
\end{proof}

\begin{proof}[Proof of Theorem~\ref{thm:equal}]
When $k$ is a power of two, the theorem follows from Lemma~\ref{onepower}. Otherwise, let $\Delta_i$ be defined by $L_a(S_{1,k'}^{(i)})=k'w-\Delta_i$. Initially, $|\Delta_0|\leq kw\leq rk$. By Lemma~\ref{four},
\begin{equation}
    |\Delta_i|\leq \frac{|\Delta_{i-1}|}{2}+2k'-1.
\end{equation}
The change of sign may occur in different iterations for different jobs. Notice that when the sign changes, Lemma~\ref{four} gives $|\Delta_i|\leq 2k'-1$. Once $|\Delta_i|\leq 4k'$, it remains so in all subsequent iterations.

After $t=\lceil\log(rk)\rceil$ iterations, for every job $a$ we have
\begin{equation}
    |\Delta_t|\leq\frac{rk}{2^t} +(2k'-1)\left(1+\frac12+\cdots+\frac1{2^{t-1}}\right)<4k'.
\end{equation}
To obtain a bound for each column, we perform one more iteration. Fix a column and consider the last step in which it was included. If it was Step~1, Lemma~\ref{one} gives an error of at most $|\Delta_t|/k'+1\leq 5$ from $w$. If it was Step~2, the error by Lemma~\ref{two} is at most
\begin{equation}
    \frac{d}{k'}\frac{|\Delta_t|}{k'}+2-\frac{d}{k'} \leq 2+\frac{3d}{k'}\leq 5.
\end{equation}
Finally, if it was Step~3, Lemma~\ref{three} gives an error of at most $4\theta+2\leq 4$. Thus $T=S^{(\infty)}$ satisfies~\eqref{eq:b1}. Each application of \PowerTwo\ permutes entries within their own rows, so $T$ is isomorphic to $S$.

There are $O(\log(rk))$ iterations and at most three calls to \PowerTwo\ per iteration. Since $m=rk$ in the original schedule, the running time is $O(m\log^3 m)$.
\end{proof}

\subsection{Graph algorithm in \texorpdfstring{$O(m\log m)$}{O(m log m)} time}\label{sec:color}

We next give an algorithm using a fast edge coloring of a bipartite multigraph. We will show that for any fixed job the weights assigned to any two resources differ by at most one.

\begin{theorem}\label{thm:color}
Given $M$, the graph algorithm \ColorSchedule\ constructs a matrix $M'$ isomorphic to $M$ in $O(m\log m)$ time such that, for all $u$ and $k$,
\begin{equation}
    \left|L_u(M'_k)-L_u(M)/s\right|\leq 1-1/s.
\end{equation}
\end{theorem}

In the unweighted case, the number of occurrences of $u$ in any column is at least $\lfloor L_u(M)/s\rfloor$. Thus all feasible integral requirements $C_u$ are met exactly or exceeded. We first define a coloring multigraph of $M$.

\begin{definition}[Coloring multigraph]\label{def:color}
Define a bipartite multigraph $G$ with vertex set $V=V_n\cup V_r$ such that $|V_n|=n$ and $|V_r|=r$. Each node in $V_n$ corresponds to a distinct symbol and each node in $V_r$ corresponds to a distinct row. Draw an edge between $u\in V_n$ and $v\in V_r$ every time the symbol associated to $u$ is present in the row associated to $v$.

Next construct the coloring multigraph $G'$ from $G$. First we modify $V_n$, yielding $\widetilde V_n$. For each node $u\in V_n$, identify all entries in $M$ of the form $(u,\cdot)$ and create a node in $\widetilde V_n$ for each entry. We label each node in $\widetilde V_n$ by the corresponding pair in $M$ and retain its row and column indices. For a fixed $u$, we sort the nodes of the form $(u,\cdot)$ in nonincreasing order of their second coordinate. Denote this order by $(u,w_1),(u,w_2),\ldots$.

Finally, we define a new vertex set $V'_n$. For each $u$, group $(u,w_1),(u,w_2),\ldots$ into consecutive batches of size $s$, with a single batch at the end whose size can be less than $s$. For each batch, construct a node $u'\in V'_n$ whose label consists of the entries in that batch. Thus the label of a full batch is of the form
\begin{equation}
    (u,w_{hs+1}),(u,w_{hs+2}),\ldots,(u,w_{hs+s})
\end{equation}
for some nonnegative integer $h$. The vertex set of $G'$ is $V'=V'_n\cup V_r$.

For each entry in the batch $u'\in V'_n$, draw an edge from $u'$ to its row $v\in V_r$ and associate the entry with this edge. Thus $p$ entries from the same row give rise to $p$ parallel edges.
\end{definition}

\begin{fact}
In the coloring multigraph $G'$, the degree of any $v\in V_r$ is $s$ and the degree of any $u'\in V'_n$ is at~most~$s$.
\end{fact}
\begin{proof}
The first statement follows since each row has $s$ entries. The number of edges incident to each $u'\in V'_n$ is the size of the batch labeling it. Only the last batch for a symbol can have size less than $s$.
\end{proof}

Finally, we edge color this multigraph with $s$ colors. Such a coloring exists by K\"onig's edge coloring theorem~\cite{konig16}. We denote a proper edge coloring by \textsc{Coloring}$(G',s)$. It specifies a permutation of each row. If an edge between $u'\in V'_n$ and $v\in V_r$ is given color $c\in[s]$, then the entry in row $v$ associated with this edge is placed in column $c$. The full algorithm is given below.

\begin{algorithm}
\caption{\ColorSchedule$(M)$}\label{alg:color}
\begin{algorithmic}[1]
\Require An $r\times s$ matrix $M$ of pairs.
\Ensure A matrix $M'$ isomorphic to $M$ satisfying Theorem~\ref{thm:color}.
\State From $M$, construct the bipartite coloring multigraph $G'$ of Definition~\ref{def:color}.
\State Construct a proper edge coloring $\mathcal C\gets\textsc{Coloring}(G',s)$.
\For{each edge $e=(u',v)$ of $G'$, where $u'\in V'_n$ and $v\in V_r$}
    \State Let $c_e$ be the color of $e$ in $\mathcal C$.
    \State Let $M_{ji}$ be the entry in the row corresponding to $v$ associated with $e$.
    \State $M'_{j,c_e}\gets M_{ji}$
\EndFor
\State \Return $M'$
\end{algorithmic}
\end{algorithm}

\begin{fact}
The output of \ColorSchedule$(M)$ is a valid permutation of each row of $M$.
\end{fact}
\begin{proof}
The degree of each node in $V_r$ is $s$, so the $s$ edges incident to it have different colors. Each entry of the row is associated with exactly one of these edges. This forces each row of $M'$ to be a permutation of the corresponding row of $M$.
\end{proof}

\begin{fact}
\ColorSchedule$(M)$ runs in $O(m\log m)$ time, where $m=rs$.
\end{fact}
\begin{proof}
The construction of the coloring multigraph takes $O(m\log m)$ time due to the sorting procedure. We need only construct nodes for symbols present in $M$. For coloring a bipartite multigraph of maximum degree $\Delta$ with $\Delta$ colors, Schrijver's algorithm~\cite{schrijver1998bipartite} takes $O(|E|\Delta)$ time and the algorithm of Cole, Ost and Schirra~\cite{cole1999edge} takes $O(|E|\log\Delta)$ time for $\Delta\geq 2$. Since $|E'|=rs$ and $\Delta=s$ for our graph, the running time follows. For $s=1$ we simply return $M$.
\end{proof}

\begin{proof}[Proof of Theorem~\ref{thm:color}]
Consider a fixed symbol $u$ occurring in $M$. Denote by $V'_{n,u}$ the vertices in $V'_n$ whose labels consist of pairs of the form $(u,\cdot)$. For each color $c\in[s]$, there is a single edge of that color incident to each vertex in $V'_{n,u}$, with the possible exception of one vertex, which we call the remainder vertex $v^\ast$. For $v\in V'_{n,u}$, denote by $\mathrm{range}(v)$ the difference between the largest and smallest second coordinates in its label. Denote by $\mathrm{high}(v)$ the largest second coordinate in its label.

Consider two colors $c$ and $c'$. In the corresponding columns of $M'$, the entries involving symbol $u$ are
\begin{equation}
    (u,w_1),(u,w_2),\ldots,(u,w_\ell) \qquad\text{and}\qquad (u,w'_1),(u,w'_2),\ldots,(u,w'_{\ell'}),
\end{equation}
listed in the order of the batches. Since only the remainder batch can contribute to one column and not the other, $|\ell-\ell'|\leq 1$.

Assume first that $\ell=\ell'$. The two columns receive entries from exactly the same batches. Thus
\begin{equation}
    \left|\sum_{i=1}^{\ell}w_i-\sum_{i=1}^{\ell'}w'_i\right| \leq\sum_{i=1}^{\ell}|w_i-w'_i| \leq\sum_{v\in V'_{n,u}}\mathrm{range}(v)\leq 1.
\end{equation}
Here $w_i$ and $w'_i$ belong to the same batch. The last inequality follows since the smallest weight in one batch is at least the largest weight in the next batch and all the weights are in $(0,1]$.

Finally, without loss of generality, assume that $\ell=\ell'+1$. In this case the extra entry in column $c$ comes from $v^\ast$. Thus
\begin{align*}
 \left|\sum_{i=1}^{\ell}w_i-\sum_{i=1}^{\ell'}w'_i\right| &\leq\sum_{i=1}^{\ell'}|w_i-w'_i|+w_\ell\\
 &\leq\sum_{v\in V'_{n,u},\,v\ne v^\ast}\mathrm{range}(v) +\mathrm{high}(v^\ast)\leq 1,
\end{align*}
where the last inequality follows from
\begin{equation}
    \sum_{v\in V'_{n,u},\,v\ne v^\ast}\mathrm{range}(v) \leq\max_{v\in V'_{n,u}}\mathrm{high}(v)-\mathrm{high}(v^\ast).
\end{equation}

This implies that for a fixed symbol, the column sums differ by at most $1$ for each pair of columns. Comparing column $c$ with each of the other $s-1$ columns and taking the average gives
\begin{equation}
    \left|L_u(M'_c)-\frac{1}{s}L_u(M)\right| \leq\frac{1}{s}\sum_{c'\ne c}|L_u(M'_c)-L_u(M'_{c'})| \leq 1-\frac{1}{s}.
\end{equation}
In particular, $L_u(M'_c)\geq C_u-1$.
\end{proof}

\section{General case}\label{sec:general}

In this section, we now allow the demands of a job to change depending on the resource, which corresponds to $C_{uk}$ being arbitrary. In Section~\ref{sec:reduction} we show how to round a feasible solution of the fractional relaxation, using Lemma~\ref{thm:fair}. We prove this fair independent set approximation lemma in Section~\ref{sec:fair}.

\subsection{Reduction to fair independent set}\label{sec:reduction}

Our reduction will first make use of a standard \emph{fractional relaxation} of our problem. We can then apply linear programming methods. The key additional idea lies in how we round the resulting solution to satisfy the permutation constraint without incurring too much additional error.

Recall that $j\in[r]$ corresponds to a row, $i\in[s]$ to a column, and $u\in[n]$ to a symbol or job. Denote $M_{ji}=(u_{ji},w_{ji})$ for $w_{ji} \in (0,1]$ and $u_{ji} \in [n]$. The same pair may appear multiple times in row $j$; as a result, define $I_j$ to be the set of column indices of the first appearance of each distinct pair in row $j$.  For $i \in I_j$, define
\begin{equation}
    a_{ji}=|\{i'\in[s]\mid M_{ji'}=M_{ji}\}|.
\end{equation}
In the unweighted case, $|I_j|$ is simply the number of distinct symbols in row $j$. In the weighted case this value can be larger, since two occurrences of the same symbol with different weights must be distinguished.  If all the pairs in row $j$ are distinct, then $I_j=[s]$ and $a_{ji}=1$ for all $i$.

Next, we define variables $x_{jik}$ with $j\in[r]$, $i\in I_j$ and $k\in[s]$. These represent a relaxation of a Boolean variable that indicates whether the element in $M_{ji}$ is reassigned to column $k$ in row $j$.  Using these variables, we define the LP below:

\begin{definition}[Fractional LP]\label{def:lp}
Call $\LP(M,C)$ the linear program whose variables $x_{jik}$ obey the constraints
\begin{equation}\label{eq:lp}
\begin{aligned}
 x_{jik}&\geq 0 && j\in[r],\ i\in I_j,\ k\in[s],\\
 \sum_{k\in[s]} x_{jik}&=a_{ji} && j\in[r],\ i\in I_j,\\
 \sum_{i\in I_j}x_{jik}&=1 && j\in[r],\ k\in[s],\\
 \sum_{\substack{j\in[r],\,i\in I_j\\ u_{ji}=u}} w_{ji}x_{jik}&\geq C_{uk} &&u\in[n],\ k\in[s].
\end{aligned}
\end{equation}
\end{definition}

Note that if the $x_{jik}$'s are integers, the only feasible solutions correspond to permutations within the rows of $M$ satisfying the requirements. Indeed, the third constraint assigns exactly one pair to each position and the second fixes the frequency distribution of distinct pairs in the row.  There are at most $rs^2$ variables, and standard linear programming algorithms give us a solution to $\LP(M,C)$ in polynomial time if it is feasible.

Next, we need to round the solution so that the row permutation constraint is exactly satisfied. We will do this iteratively. Define $Q$ to be the smallest power of two at least $2rs$. Let $y_{jik}=\lfloor Qx_{jik}\rfloor$ and define the \emph{deficits}
\begin{equation}\label{eq:deficits}
 \alpha_{ji}=Qa_{ji}-\sum_{k\in[s]}y_{jik},\qquad \beta_{jk}=Q-\sum_{i\in I_j}y_{jik}.
\end{equation}
These are nonnegative integers and satisfy $\sum_i\alpha_{ji}=\sum_k\beta_{jk}$ for each $j$, since $\sum_i a_{ji}=s$. Our goal will be to find nonnegative integers $f_{jik}$ such that
\begin{equation}\label{eq:fill}
 \sum_{k\in[s]} f_{jik}=\alpha_{ji},\qquad \sum_{i\in I_j} f_{jik}=\beta_{jk}.
\end{equation}
We then replace $y_{jik}$ with $y'_{jik}=y_{jik}+f_{jik}$. Thus $y'_{jik}$ are integer valued and have zero deficit:
\begin{equation}
    \sum_{k\in[s]}y'_{jik}=Qa_{ji},\qquad
    \sum_{i\in I_j}y'_{jik}=Q.
\end{equation}
We say that this assignment has \emph{capacity} $Q$. More generally, we say the capacity is $q$ if these equalities hold with $q$ in place of $Q$.

Determining the $f_{jik}$'s can be done in polynomial time by solving an integer transportation problem. We instead present a simpler and more transparent greedy algorithm below.

\begin{algorithm}
\caption{\FillDeficit$(\alpha,\beta)$}\label{alg:fill}
\begin{algorithmic}[1]
\Require Nonnegative integral deficits with $\sum_i\alpha_{ji}=\sum_k\beta_{jk}$ for each $j$.
\Ensure Nonnegative integers $f_{jik}$ satisfying~\eqref{eq:fill} for the input deficits.
\State Initialize $f_{jik}\gets 0$ for all $j,i,k$.
\For{each row $j\in[r]$}
    \While{there exists an $i\in I_j$ with $\alpha_{ji}>0$}
        \State Choose $i\in I_j$ and $k\in[s]$ with $\alpha_{ji}>0$ and $\beta_{jk}>0$.
        \State $\delta\gets\min(\alpha_{ji},\beta_{jk})$
        \State $f_{jik}\gets f_{jik}+\delta$
        \State $\alpha_{ji}\gets\alpha_{ji}-\delta$ and $\beta_{jk}\gets\beta_{jk}-\delta$
    \EndWhile
\EndFor
\State \Return $f$
\end{algorithmic}
\end{algorithm}

\begin{lemma}\label{lem:fill}
\FillDeficit\ terminates after at most $2rs$ iterations of the while loop and outputs nonnegative integers $f_{jik}$ satisfying the deficit constraints.
\end{lemma}
\begin{proof}
We fix the row index $j\in[r]$ and show that for each fixed value of the row index, the algorithm requires at most $2s$ iterations.

Note that the identity $\sum_i\alpha_{ji}=\sum_k\beta_{jk}$ is maintained after every update. This means that if there exists an $\alpha_{ji}>0$ for a particular row $j$, there must exist a $\beta_{jk}>0$ for some $k$. Next, define a potential function
\begin{equation}
    \Phi_j=|\{k\mid\beta_{jk}>0\}|+|\{i\mid\alpha_{ji}>0\}|.
\end{equation}
The maximum value of $\Phi_j$ is at most $2s$, and after each iteration of the while loop its value decreases by at least one. Therefore the while loop terminates after at most $2s$ iterations for row $j$.

Finally, by construction $\sum_k f_{jik}+\alpha_{ji}$ and $\sum_i f_{jik}+\beta_{jk}$ do not change after each iteration of the while loop. The initial values of these invariants are the input deficits. Since all the deficits are zero at termination, the output satisfies~\eqref{eq:fill}.
\end{proof}

The new values $y'_{jik}$ additionally obey
\begin{align}\label{eqn:initanalysis}
 \frac1Q\sum_{j,i:\,u_{ji}=u}w_{ji}y'_{jik} &\geq \frac{1}{Q}\sum_{j,i:\,u_{ji}=u}w_{ji} \lfloor Q x_{jik} \rfloor \nonumber \\
 &\geq \sum_{j,i:\,u_{ji}=u}\left(w_{ji} x_{jik} - \frac{1}{Q}\right) \geq C_{uk}-\frac12.
\end{align}
where we use that there are $\leq rs$ terms in the sum, $f_{jik} \geq 0$, and $Q \geq 2rs$.

From now on, our goal is to reduce the capacity by repeatedly dividing by two while ensuring that the resulting assignment is still integer valued. If we succeed in doing this and incur a small error each time we divide by two, then after $O(\log Q)$ rounds all the values will be either $0$ or $1$, satisfying the original hard constraints of the LP and the aggregate error is small. We first define the following bipartite graph.

\begin{definition}\label{def:odd}
Given nonnegative integers $y_{jik}$ of capacity $q>1$, where $q$ is a power of two, construct a bipartite graph $G_j$ for each $j\in[r]$. The nodes of $G_j$ are divided into two sets $A_j$ and $B_j$, where nodes in $A_j$ are labeled by $i\in I_j$ and nodes in $B_j$ are labeled by $k\in[s]$. An edge $e_{jik}$ between $i\in A_j$ and $k\in B_j$ is drawn if $y_{jik}$ is odd. Call $G=\bigcup_j G_j$, where the vertex sets of the $G_j$'s are disjoint.
\end{definition}

\begin{fact}\label{fact:cycles}
$G_j$ can be decomposed into a union of edge-disjoint simple even cycles for all $j$.
\end{fact}
\begin{proof}
Note that every node in $G_j$ has even degree. Indeed, the degree of $i\in A_j$ has the same parity as $\sum_k y_{jik}=qa_{ji}$, and the degree of $k\in B_j$ has the same parity as $\sum_i y_{jik}=q$, both of which are even. Removing the edges of a simple cycle preserves this property, and repeatedly doing this produces the decomposition into edge-disjoint cycles.  Each cycle is even because $G_j$ is bipartite.
\end{proof}

We would like to assign the color $(u_{ji},k)$ and weight $w_{ji}$ to the edge $e_{jik}$. In the unweighted case, this gives at most one edge of any given color on a cycle. In fact, in a fixed row $j$ there is just one index $i\in I_j$ for symbol $u$, if present, and hence at most one edge corresponding to $(u,k)$ in $G_j$.

In the weighted case, suppose that $(u,w_{ji})$ and $(u,w_{ji'})$ are present in the same row and $w_{ji}\ne w_{ji'}$. Both $e_{jik}$ and $e_{ji'k}$ may belong to the same cycle. However, these are the only two edges on this cycle that can correspond to $(u,k)$, since the cycle visits the node $k\in B_j$ only once. This leads to the following modification\footnote{These modifications are technically unnecessary because the result in Appendix~\ref{app:repeated} allows for arbitrary numbers of repeated colors on each cycle.}.

\begin{definition}[Color and weight assignment to $G_j$]\label{def:two-colors}
Fix the decomposition of Fact~\ref{fact:cycles}. For each cycle and each pair $(u,k)$, list the edges $e_{jik}$ on that cycle with $u_{ji}=u$ in increasing order of $i$. Assign the first edge, if present, color $(u,k,1)$ and the second edge, if present, color $(u,k,2)$. Assign edge $e_{jik}$ to have weight $w_{ji}$.
\end{definition}

We use the same two colors for $(u,k)$ on all the cycles and in all the rows. Thus each cycle has at most one edge of any given color, and we need to add the estimates for at most two colors to obtain the estimate for $(u,k)$. When all occurrences of a symbol in a given row have the same weight, only the first color is needed for that symbol in that row.

We now apply Lemma~\ref{thm:fair}, which we prove in Section~\ref{sec:fair}. Construct $G_d$ by replacing each even cycle of the decomposition of $G$ by its line graph, taking a separate copy for each cycle. In particular, two vertices of $G_d$ are adjacent if their corresponding edges are consecutive on the \emph{same} cycle. Edges of different cycles may be incident to the same node of $G$ without their corresponding vertices being adjacent in $G_d$. Each vertex inherits the color and weight of its edge. Thus $G_d$ is a disjoint union of even cycles satisfying the hypothesis of Lemma~\ref{thm:fair}. We do not need the total number of vertices of any one color to be even.

Applying Lemma~\ref{thm:fair} to $G_d$, we obtain a set of edges $E_{\mathrm{ind}}$ of the original graph $G$. If $G_d$ is empty, take $E_{\mathrm{ind}}=\varnothing$. Each edge in $E_{\mathrm{ind}}$ corresponds to an odd entry $y_{jik}$. We construct
\begin{equation}\label{eq:halve}
 z_{jik}=
 \begin{cases}
 y_{jik}/2 &\text{if $y_{jik}$ is even},\\
 (y_{jik}+1)/2 &\text{if $y_{jik}$ is odd and $e_{jik}\in E_{\mathrm{ind}}$},\\
 (y_{jik}-1)/2 &\text{if $y_{jik}$ is odd and $e_{jik}\notin E_{\mathrm{ind}}$}.
 \end{cases}
\end{equation}

Recall that $\sum_i y_{jik}=q$ and $\sum_k y_{jik}=qa_{ji}$. Note that for each vertex of $G$, at most half of the edges incident to it are in $E_{\mathrm{ind}}$. To see this, consider the two edges incident to this vertex on any one of the cycles containing it. At most one of these two edges can be in $E_{\mathrm{ind}}$, since the corresponding vertices in $G_d$ are adjacent. The decomposition pairs up all the edges incident to this vertex in this manner. Thus, for each pair of odd entries, at most one is rounded up. This implies that
\begin{equation}
    \sum_{i\in I_j}z_{jik}\leq q/2,\qquad
    \sum_{k\in[s]}z_{jik}\leq qa_{ji}/2.
\end{equation}
However, we want to enforce these constraints exactly. We can therefore apply \FillDeficit\ to
\begin{equation}\label{eq:refill}
 \alpha_{ji}=qa_{ji}/2-\sum_k z_{jik},\qquad \beta_{jk}=q/2-\sum_i z_{jik}.
\end{equation}
The sums of the two sets of deficits in each row are again equal. This gives us $z'_{jik}=z_{jik}+f_{jik}$ of capacity $q/2$.

This corresponds to one iteration of dividing the capacity by two. We continue until the capacity is one, in which case we have a solution to the desired hard constraints. It remains to show that the error incurred is small. The full algorithm is given below.

\begin{algorithm}
\caption{\FairSchedule$(M,C)$}\label{alg:fairschedule}
\begin{algorithmic}[1]
\Require Matrices $M$ and $C$ for which $\LP(M,C)$ is feasible.
\Ensure A matrix $M'$ isomorphic to $M$ satisfying Theorem~\ref{thm:general}.
\State Construct $I_j$ and the multiplicities $a_{ji}$ for each row $j$.
\State Solve $\LP(M,C)$ and denote a feasible solution by $x$.
\State Let $Q$ be the smallest power of two at least $2rs$.
\State $y_{jik}\gets\lfloor Qx_{jik}\rfloor$ for all $j,i,k$
\State Compute $\alpha,\beta$ by~\eqref{eq:deficits} and set $f\gets\FillDeficit(\alpha,\beta)$.
\State $y\gets y+f$ and $q\gets Q$
\While{$q>1$}
    \State Construct the bipartite graphs $G_j$ from $y$ and decompose each into simple even cycles.
    \State Assign colors and weights as in Definition~\ref{def:two-colors} and construct $G_d$.
    \State Run \ChainLog\ on the cycles of $G_d$ and denote the corresponding edges of $G$ by $E_{\mathrm{ind}}$.
    \State Compute $z_{jik}$ from $y_{jik}$ and $E_{\mathrm{ind}}$ by~\eqref{eq:halve} for all $j,i,k$.
    \State Compute $\alpha,\beta$ by~\eqref{eq:refill} and set $f\gets\FillDeficit(\alpha,\beta)$.
    \State $y\gets z+f$ and $q\gets q/2$
\EndWhile
\State For each $j,k$, set $M'_{jk}\gets M_{ji}$ for the unique $i\in I_j$ with $y_{jik}=1$.
\State \Return $M'$
\end{algorithmic}
\end{algorithm}

We now prove that the additive error is logarithmic, assuming Lemma~\ref{thm:fair} about the fair independent set problem.

\begin{proof}[Proof of Theorem~\ref{thm:general}]
During each iteration of the while loop, the capacity is reduced by a factor of two. Suppose the assignment at the beginning of one iteration is $y_{jik}$ and the assignment at the end of the iteration is $z'_{jik}$. Denote the value before \FillDeficit\ by $z_{jik}$. Then, since $z'_{jik}\geq z_{jik}$, we have
\begin{equation}
    \sum_{j,i:\,u_{ji}=u}w_{ji}z'_{jik} \geq \sum_{j,i:\,u_{ji}=u}w_{ji}z_{jik}.
\end{equation}
Next, we relate $z_{jik}$ and $y_{jik}$ via~\eqref{eq:halve}. For this, we additionally define
\begin{equation}
    O_{u,k}=\sum_{\substack{j,i:\,u_{ji}=u\\ y_{jik}\text{ odd}}}w_{ji},
    \hspace{0.75cm} R_{u,k}=\sum_{\substack{j,i:\,u_{ji}=u\\ e_{jik}\in E_{\mathrm{ind}}}}w_{ji}.
\end{equation}
Here $O_{u,k}$ is the weight of all the odd entries corresponding to $(u,k)$, and $R_{u,k}$ is the weight of those that we round up.

By Definition~\ref{def:two-colors}, the vertices of $G_d$ contributing to $O_{u,k}$ are precisely the vertices of colors $(u,k,1)$ and $(u,k,2)$. Those contributing to $R_{u,k}$ are the vertices of these two colors in the independent set. Adding the two inequalities of Lemma~\ref{thm:fair} gives
\begin{equation}
    R_{u,k}\geq \tfrac12 O_{u,k}-O(\log m),
\end{equation}
since $G_d$ has at most $rs^2\leq m^2$ vertices. In particular, the error is incurred at most twice for a fixed $(u,k)$, irrespective of the number of cycles containing entries corresponding to $(u,k)$. It follows from~\eqref{eq:halve} that
\begin{align*}
 \sum_{j,i:\,u_{ji}=u}w_{ji}z_{jik} &=\frac12\sum_{j,i:\,u_{ji}=u}w_{ji}y_{jik} -\frac12 O_{u,k}+R_{u,k}\\
 &\geq\frac12\sum_{j,i:\,u_{ji}=u}w_{ji}y_{jik}-O(\log m).
\end{align*}

We iterate this process until the capacity is one. Call the final assignment $\widetilde x_{jik}$ and recall that the assignment at the start of the first iteration was $y'_{jik}$. The error incurred in any one iteration is halved in each subsequent iteration. Thus
\begin{align*}
 \sum_{j,i:\,u_{ji}=u}w_{ji}\widetilde x_{jik} &\geq \frac1Q\sum_{j,i:\,u_{ji}=u}w_{ji}y'_{jik} -O(\log m)\left(1+\frac12+\cdots+\frac{2}{Q}\right)\\
 &\geq C_{uk}-O(\log m),
\end{align*}
where in the last line we used~\eqref{eqn:initanalysis} and the sum of the geometric series. Since the final capacity is one, each position receives one entry and each pair in row $j$ is used exactly $a_{ji}$ times. The sum on the left is therefore $L_u(M'_k)$.

The initial LP can be solved in polynomial time. By Lemma~\ref{lem:fill}, each application of \FillDeficit\ takes polynomial time. The construction and decomposition of the graphs and the application of Lemma~\ref{thm:fair} also take polynomial time. Since the number of iterations of the while loop is $O(\log m)$, this proves the running time bound.
\end{proof}

\subsection{Fair independent set with logarithmic additive error}\label{sec:fair}

We first show how to find a fair independent set with logarithmic additive error for each color in the unweighted case.

\begin{lemma}\label{loglemma}
\postdisplaypenalty=10000
Given a vertex-colored graph $G=(V,E)$ which is a disjoint union of even cycles on $N$ vertices, suppose each cycle contains at most one vertex of any given color. There is a deterministic polynomial time algorithm that finds an independent set $I$ such that, for every color $c$,
\begin{equation}
    |I\cap V_c|\geq\frac{|V_c|}{2}-O(\log N),
\end{equation}
where $V_c$ is the set of vertices of color $c$.
\end{lemma}

\par\addvspace{.4\baselineskip}
\noindent\begin{minipage}{\linewidth}
In order to prove this lemma, we first introduce the following definitions.

\begin{definition}[Active vertices and colors]\label{unweighted}
\leavevmode
\begin{enumerate}
\item For every vertex $v$, initially assign $z_v=1/2$ and maintain
\begin{equation}
 0\leq z_v\leq 1\quad v\in V,\qquad z_u+z_v\leq 1\quad uv\in E.
\end{equation}
\item A vertex $v$ is \emph{active} when $0<z_v<1$. For each color $c$ we set $W_c=\sum_{v\in V_c}z_v$. Initially $W_c=|V_c|/2$.
\item We say that a color $c$ is active if it has at least one active vertex.
\end{enumerate}
\end{definition}
\end{minipage}
\par\addvspace{.4\baselineskip}

In the end, we have $z_v$ set to $0$ or $1$ for each $v$. The independent set is $I=\{v\mid z_v=1\}$, and our goal is to achieve $W_c\geq |V_c|/2-O(\log N)$ for all $c$.

\begin{definition}[Active components]
An active component is a component of the subgraph induced by the active vertices. Each such component $A$ is either a path or an even cycle. We maintain a parameter $\lambda_A$, $0<\lambda_A<1$, so that the values of $z_v$ along $A$ alternate between $\lambda_A$ and $1-\lambda_A$. A single active vertex is considered a path.
\end{definition}

We will perform two operations that we call $\Cut$ and $\Fix$. We define them below.

\begin{definition}
For an active vertex $v$, \Cut$(v)$ sets $z_v=0$. The vertex $v$ is no longer active afterwards.
\end{definition}

\begin{definition}
Given an assignment $\lambda_A$ for each active component $A$ of $G$, a \Fix\ operation changes the $\lambda_A$'s, preserving $W_c$ for every color $c$, until at least one $\lambda_A$ becomes $0$ or $1$. The corresponding component becomes inactive.
\end{definition}

While a \Cut\ deals with an active vertex, a \Fix\ operation deals with the entire collection of active components. When a \Cut\ is performed on an active vertex $v$ in a cycle, the cycle becomes a path. If, on the other hand, $v$ is on a path, the path may split into two paths or remain as one if $v$ is at either end of the path. A path consisting of $v$ alone disappears after a $\Cut$. The remaining vertices retain their values and hence the values still alternate on each of the resulting paths.

In general, if the number of active components exceeds the number of active colors, we can perform a \Fix\ operation to reduce the number of components. We will sometimes be able to perform a \Fix\ even when there are fewer components than colors. We give the details of the implementation below.

Each active component $A$ has a $\lambda_A$ strictly between $0$ and $1$. Since $A$ is bipartite, split the vertices of $A$ into two sets $X_A$ and $Y_A$, and set $z_v=\lambda_A$ for $v\in X_A$ and $z_v=1-\lambda_A$ for $v\in Y_A$.  Note that even when $\lambda_A = 1/2$, we still distinguish vertices in $X_A$ and $Y_A$.

Suppose we increment $\lambda_A$ to $\lambda_A+t\delta_A$ for every $A$. The value of $z_v$ increases by $t\delta_A$ on $X_A$ and decreases by $t\delta_A$ on $Y_A$. We want to choose $\delta_A$ so that $W_c$ remains the same for every color $c$. Define a matrix $B$ whose rows are active colors and whose columns are  active components. Since each color appears at most once in each active component, we have
\begin{equation}\label{eq:matrix}
\postdisplaypenalty=10000
 B(c,A)=
 \begin{cases}
  1 &\text{if vertex of color $c$ in $A$ is in $X_A$},\\
 -1 &\text{if vertex of color $c$ in $A$ is in $Y_A$},\\
  0 &\text{if $A$ does not contain a vertex of color $c$}.
 \end{cases}
\end{equation}
The change in $W_c$ after incrementing $\lambda_A$ is $t\sum_A B(c,A)\delta_A$.

If the columns of $B$ are linearly dependent, we can find a nonzero solution to $B\delta=0$ by Gaussian elimination. This is always the case when the number of components is strictly larger than the number of active colors. However, we also want $0\leq\lambda_A+t\delta_A\leq 1$ for all $A$. Thus, we choose
\begin{equation}\label{eq:fix}
 t=\min\left( \left\{\frac{1-\lambda_A}{\delta_A}\ \middle|\ \delta_A>0\right\} \cup \left\{\frac{\lambda_A}{-\delta_A}\ \middle|\ \delta_A<0\right\} \right).
\end{equation}
This choice of $t$ gives the largest possible change that ensures that all the $\lambda_A$'s remain in $[0,1]$ and that at least one of them is $0$ or $1$. Thus a single \Fix\ reduces the number of active components by at least one.

For two adjacent active vertices, the sum of their values remains one. Any inactive neighbor of an active vertex has value zero, since a vertex of value one cannot have an active neighbor. Thus the edge constraints in Definition~\ref{unweighted} are maintained by a \Fix. They are also maintained by a \Cut, since a \Cut\ only decreases the value of a vertex.

After each \Fix\ we remove the inactive components and update the set of active colors. We repeat the operation until the columns of $B$ corresponding to the remaining active components are linearly independent. We can then assign to each component a color present in that component so that no two components are assigned the same color. This is due to the following fact:

\begin{fact}\label{fact1}
If the columns of a matrix $B$ are linearly independent, then each column can be assigned a distinct row in which it has a nonzero entry. Such an assignment can be found in polynomial time.
\end{fact}
\begin{proof}
Let $p$ be the number of columns. There are $p$ rows which together with these columns form a nonsingular submatrix. At least one term in the expansion of its determinant is nonzero. The $p$ entries in that term give the desired assignment. To find such an assignment in polynomial time, construct a bipartite graph with one node for each row and one for each column, joining a row to a column if the corresponding entry is nonzero. A matching saturating the columns gives the assignment and can be found in polynomial time.
\end{proof}

We now define the algorithm. Let $\mathcal P$ be the collection of even cycles of $G$. We first perform a sequence of \Fix\ operations and then use Fact~\ref{fact1} to assign a distinct color to each remaining cycle. In each such cycle we \Cut\ the vertex of the assigned color. In this way we obtain a collection of paths, having performed at most one \Cut\ of any given color.

In each subsequent round, we consider the active paths in nonincreasing order of the number of active colors in them. We perform at most two \Cut\ operations on each path, one in each half of the path, and at most eight \Cut\ operations of any color in a round. For each half we start at the middle of the path and scan towards the corresponding end.

\begin{algorithm}
\caption{\ChainLog$(\mathcal P)$}\label{alg:ChainLog}
\begin{algorithmic}[1]
\Require A collection $\mathcal P$ of disjoint even cycles, each containing at most one vertex of any given color.
\Ensure An independent set $I$ satisfying Lemma~\ref{loglemma} in the unweighted case and Lemma~\ref{thm:fair} in the weighted case.
\State Set $z_v\gets 1/2$ for all $v$ and choose the two sets of alternate vertices on each cycle.
\State Perform \Fix\ operations until the columns of $B$ are linearly independent.
\State Assign a distinct color to each remaining cycle by Fact~\ref{fact1}.
\State In each remaining cycle, \Cut\ the vertex of the assigned color.
\State Let $\mathcal P$ be the resulting collection of active paths.
\While{$\mathcal P\ne\varnothing$}
    \State Set $b_c\gets0$ for each color $c$.
    \State Sort the paths in $\mathcal P$ in nonincreasing order of the number of active colors.
    \For{each path $P$ in this order}
        \State Let $v_1,v_2,\ldots,v_\ell$ be the vertices of $P$ in order and $a\gets\lfloor\ell/2\rfloor$.
        \State Scan $v_a,v_{a-1},\ldots,v_1$ for the first vertex of a color $c$ with $b_c<8$.
        \State If such a vertex exists, \Cut\ it and increase $b_c$ by one.
        \State Repeat the scan and possible \Cut\ for $v_{a+1},v_{a+2},\ldots,v_\ell$ in this order.
    \EndFor
    \State Perform \Fix\ operations until the columns of $B$ are linearly independent.
    \State Let $\mathcal P$ be the collection of remaining active paths.
\EndWhile
\State \Return $I=\{v\mid z_v=1\}$
\end{algorithmic}
\end{algorithm}

For example, suppose that $P$ consists of $v_1,v_2,\ldots,v_{11}$ in this order. Suppose that each of the colors of $v_4,v_5,v_6,v_7$ has already been cut eight times in this round and that the colors of $v_3$ and $v_8$ are still available. The two scans start at $v_5$ and $v_6$, respectively, and we obtain
\begin{equation}
    \underbrace{v_1\,v_2}_{\text{left}}\quad \underset{\text{cut}}{v_3}\quad \underbrace{v_4\,v_5\,v_6\,v_7}_{\text{middle}}\quad \underset{\text{cut}}{v_8}\quad \underbrace{v_9\,v_{10}\,v_{11}}_{\text{right}} .
\end{equation}
The paths obtained by cutting $P$ are considered for further cuts only in the next round.

The following lemma shows why $O(\log N)$ rounds suffice in \ChainLog. Given a collection of active paths $\mathcal P$, define $|P|$ as the number of colors in $P$, where $P\in\mathcal P$. Since each color occurs at most once in $P$, this is equal to the number of vertices in $P$. Define the potential function
\begin{equation}
    \Phi=\sum_{P\in\mathcal P}|P|^2.
\end{equation}
We show that this quantity decreases by a constant fraction in each iteration of the while loop.

\begin{lemma}\label{chainlog}
Let $\mathcal P$ be the collection of active components at the start of a round in \ChainLog. At the end of the round, let $\mathcal P'$ be the collection of active components. Then
\begin{equation}
    \sum_{P\in\mathcal P'}|P|^2\leq\frac34 \sum_{P\in\mathcal P}|P|^2.
\end{equation}
\end{lemma}

\begin{proof}
Observe that each $P\in\mathcal P$ is cut at most twice in a round and hence gives rise to at most three pieces. We partition the paths obtained immediately after the cuts into three disjoint collections $\mathcal L$, $\mathcal M$ and $\mathcal R$.

When both scans on a path $P$ result in cuts, the piece on the left of the left cut is in $\mathcal L$, the piece on the right of the right cut is in $\mathcal R$ and the piece between the two cuts is in $\mathcal M$. We discard empty pieces.

If the left scan finds no vertex available for a cut, the entire piece to the left of the right cut is in $\mathcal M$. Similarly, if the right scan finds no vertex available, the entire piece to the right of the left cut is in $\mathcal M$. If neither scan results in a cut, $P$ itself is in $\mathcal M$. In all cases, every vertex in a middle piece was passed over by one of the two scans.

We will now show that the contribution of the left and right pieces together is at most $\Phi/2$ and that of the remaining middle pieces is at most $\Phi/4$.

Every $P'\in\mathcal L\cup\mathcal R$ results from a unique $P\in\mathcal P$. Observe that $|P'|\leq |P|/2$, since we removed at least one vertex from the half of $P$ containing $P'$. At most one path in $\mathcal L$ and at most one path in $\mathcal R$ can result from the same $P$. As a result, we get
\begin{equation}
    \sum_{P'\in\mathcal L}|P'|^2\leq\frac{\Phi}{4},\qquad
    \sum_{P'\in\mathcal R}|P'|^2\leq\frac{\Phi}{4}.
\end{equation}
A \Fix\ can only remove entire paths from these collections.

We are left to consider the middle pieces. Let $\mathcal M'\subseteq\mathcal M$ be the collection of middle pieces still active after the operations \Fix\. Since the columns of $B$ corresponding to the remaining active components are linearly independent, we can assign a distinct active color to each component by Fact~\ref{fact1}. For $P'\in\mathcal M'$, let $\mathrm{color}(P')$ be the color assigned to $P'$. This color must be present in $P'$. Since its vertex was passed over in the scan, the algorithm had already performed eight cuts of this color in this round.

Let $c(P')$ be the set of the eight vertices at which these cuts took place. For $v\in c(P')$, let $d(v)$ be the path in $\mathcal P$ containing $v$ at the \emph{beginning} of the round. The larger paths were first considered, so $|d(v)|$ is at least the length of the path from which $P'$ was obtained. In particular, $|d(v)|\geq |P'|$.

Since distinct components in $\mathcal M'$ are assigned distinct colors, the sets $c(P')$ are pairwise disjoint.  Furthermore, each path $P\in\mathcal P$ is cut at most twice.  Combining these observations gives us
\begin{equation}
 8\sum_{P'\in\mathcal M'}|P'|^2 \leq \sum_{P'\in\mathcal M'}\sum_{v\in c(P')}|d(v)|^2 \leq 2\sum_{P\in\mathcal P}|P|^2.
\end{equation}
Hence, the contribution from $\mathcal M'$ is at most $\Phi/4$. Together with the estimates for $\mathcal L$ and $\mathcal R$, this proves the lemma.
\end{proof}

\begin{proof}[Proof of Lemma~\ref{loglemma}]
At the start of the first round, $\Phi\leq N^2$. As long as there is an active path, $\Phi\geq 1$. By Lemma~\ref{chainlog}, the number of rounds in \ChainLog\ is $O(\log N)$.

In converting the cycles into paths, \ChainLog\ performs at most one \Cut\ of any color. In each subsequent round it performs at most eight cuts of any color. A \Cut\ of a vertex of color $c$ decreases $W_c$ by at most one and leaves all the other $W_c$'s unchanged. Every \Fix\ preserves all the $W_c$'s. Since initially $W_c=|V_c|/2$, at termination we have
\begin{equation}
    |I\cap V_c|=W_c\geq\frac{|V_c|}{2}-O(\log N).
\end{equation}
All vertices are now inactive. By Definition~\ref{unweighted}, no two adjacent vertices can both have value one, and hence $I$ is an independent set. Each \Cut\ or \Fix\ makes at least one vertex inactive. The scans, Gaussian elimination and the matchings of Fact~\ref{fact1} can all be performed in polynomial time, so the full algorithm runs in polynomial time.
\end{proof}

We now consider the weighted case of the fair independent set problem. We assign a weight $w(v)$ to every vertex $v$ of $G$, where $0\leq w(v)\leq 1$. We adjust the definition of $W_c$ in Definition~\ref{unweighted} in the following way.

\begin{definition}
For a color $c$, define
\begin{equation}
    W_c=\sum_{v\in V_c}w(v)z_v.
\end{equation}
In particular, the initial value of $W_c$ is $\frac12\sum_{v\in V_c}w(v)$.
\end{definition}

\begin{proof}[Proof of Lemma~\ref{thm:fair}]
We use the same algorithm \ChainLog. In order to preserve $W_c$ during a \Fix\ operation, we change the matrix in~\eqref{eq:matrix} as follows. If $v$ is the vertex of color $c$ in $A$, set $B(c,A)=w(v)$ for $v\in X_A$ and $B(c,A)=-w(v)$ for $v\in Y_A$. If there is no vertex of color $c$ in $A$, set $B(c,A)=0$. The change in $W_c$ when $\lambda_A$ is replaced by $\lambda_A+t\delta_A$ for each $A$ is again $t\sum_A B(c,A)\delta_A$. Thus we can perform a \Fix\ in exactly the same manner as before.

A nonzero entry of $B$ still implies that the corresponding color is present in the component. Hence Fact~\ref{fact1} gives the distinct colors used in the proof of Lemma~\ref{chainlog}. Recall that $|P|$ is the number of colors in $P$, irrespective of their weights. The proof of Lemma~\ref{chainlog} is therefore unchanged. Finally, a \Cut\ of a vertex $v$ of color $c$ decreases $W_c$ by $w(v)z_v\leq 1$. As in the proof of Lemma~\ref{loglemma}, at termination we have
\begin{equation}
    \sum_{v\in I\cap V_c}w(v)=W_c \geq\frac12\sum_{v\in V_c}w(v)-O(\log N).
\end{equation}
\end{proof}
Note that the numbers involved in a \Fix\ can be expressed with polynomially  many bits. Further, $\delta$ can be expressed with  polynomially  many bits.
Indeed, we may express a linearly dependent column in terms of independent columns by solving a nonsingular system of equations (via Cramer's rule) and multiplying by its determinant. The determinants involved have polynomial bit length. All other operations involving $\lambda_A$, \Cut\, and \Fix\ involve bits of polynomial length.
Thus, the algorithms run in polynomial time.

\section{Bipartite matching and matroid intersection}\label{sec:extensions}

In this section, we discuss how the rounding procedure and ideas in the fair independent set algorithm can be extended to logarithmic error approximation algorithms for bipartite $b$-matchings and for matroid intersection.  We note that the bipartite $b$-matching corresponds to matroid intersection for two partition matroids.

\subsection{Bipartite matchings}\label{sec:matchround}

Recall the definition of the bipartite $b$-matching problem. Given a bipartite graph $G=(U,V,E)$ where every edge $e \in E$ has a color and weight $w(e)$ in $[0,1]$.  For each vertex $v \in  U \cup V$, a positive integer is given $b_v$.   Finally, for each color $c$, you are given a specific target $W_c$.  Find a $b$-matching in $G$ such that the number of edges incident at the vertex $v$ is at most $b_v$ (for all $v$) and the sum of the weights of the edges $e$ of color $c$ is at least $W_c$ (for all $c$).

For each edge $e$, we assign a variable $x_e \in [0,1]$ and call the assignment a fractional assignment if for all vertices $v$, the sum of $x_e$ of the edges $e$ incident on $v$ is at most $b_v$.  If such a fractional b-matching exists with the specified bounds on $W_c$s, then we can find a polynomial time b-matching meeting the bounds $b_v$ and  $W_c - O(\log |E|)$.

Recall why we used \FillDeficit\ in Section~\ref{sec:reduction}. If a position in a row was left vacant, we had to put an entry there. In a $b$-matching we may leave a vertex unmatched. We can therefore omit \FillDeficit, but we lose a useful property of the assignment. When we next divide by two, a vertex may be incident to an odd number of odd entries.

We will add edges of zero weight so that the graph can again be decomposed into even cycles, use the same rounding procedure on these cycles, and discard the extra edges. For instance, if there are three odd entries at a vertex, we add a fourth. At most, two of the original three can then be rounded up. This is just what we can afford, since the sum at this vertex is odd and its upper bound is even.

\begin{proof}[Proof of Theorem~\ref{thm:bipartite}]
As in the proof of Theorem~\ref{thm:general}, let $Q$ be the smallest power of two at least $2N$. Set $y_e=\lfloor Qx_e\rfloor$ and $q=Q$. As we successively halve $q$, we maintain the inequalities
\begin{equation}
    0\leq y_e\leq q,\qquad
    y(\delta(v))\leq qb_v.
\end{equation}
So far our proof of this theorem is similar to that of the scheduling problem. For $q>1$ let $O$ consist of the edges for which $y_e$ is odd. In the graph on these edges add one new vertex on each side. Join each old vertex of odd degree to the new vertex on the opposite side. The two new vertices have degrees of the same parity, since the sums of the degrees on the two sides are equal. If both degrees are odd, join the two new vertices. Give the added edges weight zero and a new color.

Decompose the resulting graph into even cycles as in Fact~\ref{fact:cycles} and construct $G_d$ as in Section~\ref{sec:reduction}. For a cycle of two parallel edges, complete the corresponding adjacent pair in $G_d$ to a four-cycle by adding two vertices of weight zero of the new color.

Keep the original color of every edge in $O$, however often it occurs on a cycle. Apply Lemma~\ref{lem:repeated} of Appendix~\ref{app:repeated} to all the cycles of $G_d$ together. Let $J\subseteq O$ be the original edges selected, taking $J=\varnothing$ if $O$ is empty. Since $G_d$ has $O(N)$ vertices,
\begin{equation}
    0\leq \tfrac12 W_c(O)-W_c(J)\leq O(\log N).
\end{equation}

Use~\eqref{eq:halve} to obtain $z$ by rounding up precisely the edges of $J$. At a vertex incident to $d$ edges of $O$ we added at most one edge. By the pairing argument in Section~\ref{sec:reduction}, at most $\lceil d/2\rceil$ original edges are rounded up. Thus $0\leq z_e\leq q/2$ and
\begin{equation}
    z(\delta(v))\leq\left\lceil y(\delta(v))/2\right\rceil \leq (q/2)b_v .
\end{equation}
The loss in this division is
\begin{equation}
    \tfrac12 W_c(y)-W_c(z)=\tfrac12 W_c(O)-W_c(J).
\end{equation}
Replace $y$ by $z$ and $q$ by $q/2$. At $q=1$ return $F=\{e:y_e=1\}$. The initial rounding loses at most $N/Q$ per color after scaling. No subsequent division increases the scaled weight of any color. The geometric sum in the proof of Theorem~\ref{thm:general} bounds the remaining loss by $O(\log N)$. Each of the $O(\log N)$ iterations takes deterministic polynomial time.
\end{proof}

This also gives another way to obtain Theorem~\ref{thm:general}. Use one edge for each variable $x_{jik}$ in~\eqref{eq:lp}, of color $(u_{ji},k)$ and weight $w_{ji}$. The degree bounds in row $j$ are $a_{ji}$ on one side and one on the other. Apply Theorem~\ref{thm:bipartite} to all the rows together. There are at most $rs^2\leq m^2$ edges. Since any unused copy can be put in any vacant position of its row, we need \FillDeficit\ only once, at the end.

\subsection{Two matroids}\label{sec:matroids}

Now, we pursue the more general case of rounding on a common independent set of two matroids.  We refer the reader to Sec.~\ref{sec:notation} for relevant properties of matroids used in this section.  Our goal will be to reduce the common independent set of two matroids to finding a $b$-matching in a bipartite graph at the expense of $O(\log N)$ additive error.  Applying the algorithm from the previous subsection then gives a $b$-matching that incurs $O(\log N)$ additive error, which when combined with the error incurred during the reduction gives $O(\log N)$ additive error in total.

We now discuss how the reduction works.  Draw two vertices, one corresponding to each matroid, and $N$ parallel edges between them, one for each element of $E$.  We want to select a subset of the $N$ edges so that they correspond to independent sets in both matroids.

Our reduction will refine this multigraph by repeatedly applying a sequence of ``splitting'' transformations.  Note that a $b$-matching of a graph has to satisfy a maximum incidence bound of $b_v$ at node $v$.  Suppose that after enough splitting transformations there is a degree-3 vertex (corresponding to some matroid) with incident edges labeled $a$, $b$, and $c$.  It may be the case that $\{a,b\}$ and $\{b,c\}$ are independent sets of the matroid but $\{a, c\}$ is not, which is not equivalent to uniformly imposing an incidence constraint.  However, suppose there is a degree-2 vertex, where the incident edges $a$ and $b$ are nonloops of the corresponding matroid.  Then, if the rank is 1, then we can choose $\{a\}$ or $\{b\}$ while if the rank is 2, we can choose $\{a,b\}$.  This imposes the correct incidence constraint.  Thus, we can apply Theorem~\ref{thm:bipartite} only when all degrees are $\leq 2$.

Our aim, therefore, is to bring the degree of every vertex down to $\leq 2$. We first show how to split a vertex into two without losing any weight. After splitting as much as possible, it can be the case that the degrees are too large, in which case we may have to discard some edges and lose their weights. Similarly to the \ChainLog\, procedure from the previous section, we limit the number of edges of each color that are discarded in a round. After logarithmically many rounds the degrees are such that we can use Theorem~\ref{thm:bipartite}.

We first discuss the splitting procedure.  Let $p$ be the current fractional assignment, whose value is initially $x$. Let $B$ be the set of edges incident to a vertex with matroid $\mathcal M$ and rank function $r$. Suppose that a nonempty proper subset $S$ of $B$ is tight. Following the ideas in Linhares et al.~\cite{losz20}, we split the vertex into two, one incident to the edges of $S$ and the other to those of $B\setminus S$. The associated matroids corresponding to the two vertices are $\mathcal M|S$ and $\mathcal M/S$, respectively. We leave the other ends of the edges unchanged.

The assignment $p$ is feasible at the first vertex. At the second, for $T\subseteq B\setminus S$ we have
\begin{equation}
    p(T)=p(S\cup T)-r(S)\leq r(S\cup T)-r(S)=r_{\mathcal M/S}(T).
\end{equation}
Conversely, any assignment $z$ feasible at the two new vertices satisfies, for every $T\subseteq B$,
\begin{equation}
    z(T)=z(T\cap S)+z(T\setminus S) \leq r(T\cap S)+r(T\cup S)-r(S)\leq r(T)
\end{equation}
by submodularity. Thus we need never undo a split, even if $S$ later ceases to be tight.

Recall that in Section~\ref{sec:fair}, we performed \Fix\ operations repeatedly until no nonzero change in the parameters $\lambda_A$ preserved all the color sums. Here, we will similarly define a procedure that we call \Reduce.  Let $F$ denote the set of edges we have permanently selected, which is initially empty. For each vertex $v$, let $\mathcal M_v$ denote the current matroid on the incident edges $\delta(v)$.

\begin{algorithm}
\caption{\Reduce$(G,p,F)$}\label{alg:reduce}
\begin{algorithmic}[1]
\Require The current graph $G$, a feasible fractional assignment $p$, and the set $F$ of edges already selected.
\State Find an extreme point $z$ satisfying the rank inequalities at every vertex, $z\geq 0$, and $W_c(z)=W_c(p)$ for every color $c$
\State $p\gets z$
\State Delete every edge $e$ with $p_e=0$
\For{each edge $e=uv$ with $p_e=1$}
    \State $F\gets F\cup\{e\}$
    \State Contract $e$ in both $\mathcal M_u$ and $\mathcal M_v$ and remove $e$ from $G$
\EndFor
\While{some vertex $v$ has a nonempty proper tight subset $S$ of $\delta(v)$}
    \State Split $v$ into two vertices corresponding to $S$ and $\delta(v)\setminus S$, according to the splitting procedure
\EndWhile
\State Discard isolated vertices
\State \Return $(G,p,F)$
\end{algorithmic}
\end{algorithm}

Observe that \Reduce\ preserves $W_c(p)+W_c(F)$ for every color $c$.  This follows from the fact that constructing an extreme point preserves the weight of each color by construction, deleting edges with $p_e = 0$ does not affect the total weight, and removing edges with $p_e = 1$ decreases $W_c(p)$ by $w_e$ and increases $W_c(F)$ by $w_e$.

Further, we observe that contracting $e$ preserves feasibility. Since $p_e=1$, the singleton $\{e\}$ is tight at both endpoints. Thus we can apply the splitting argument for $S=\{e\}$, which preserves feasibility.

Call a vertex $v$ \emph{tight} if $p(\delta(v))=r_v(\delta(v))$.  Since all remaining edges have fractional assignments strictly between 0 and 1, a vertex of degree 1 cannot be tight.

\begin{fact}\label{fact:rankcount}
After \Reduce, if a set $D$ of edges contains $k$ colors and meets $t$ tight vertices, then
\begin{equation}
|D|\leq t+k.
\end{equation}
\end{fact}

\begin{proof}
We first observe that $p$ remains an extreme point after \Reduce. Indeed, suppose $p$ were the midpoint of two distinct feasible assignments having the same color sums as $p$. Undoing the splits and restoring edges that were deleted or contracted would give two distinct feasible assignments whose midpoint is the extreme point chosen at the beginning of \Reduce, which contradicts the definition of an extreme point.

Now fix all variables outside $D$. Since we have applied a split for all nonempty proper tight sets, each vertex contributes at most one rank constraint with equality. Thus the variables in $D$ occur in at most $t$ rank constraints with equality, as well as $k$ equations that fix the total weight of a color.

Suppose for the sake of contradiction that $|D|>t+k$.  Then there are more variables than equations.  Hence there is a nonzero direction in which we can vary these variables while preserving all these equations.  Since all remaining variables are between $0$ and $1$ and all other inequalities have positive slack, a sufficiently small change positively or negatively in this direction gives two feasible solutions $p_+$ and $p_-$, with $p$ being a convex combination of the two.  This contradicts the extremality of $p$.
\end{proof}

After applying \Reduce, the resulting graph may not still have the degree bound needed to apply the $b$-matching algorithm in the previous subsection. Let $d_v$ be the current degree of $v$. We call $v$ a \emph{heavy vertex} if $d_v\geq3$ and define
\begin{equation}\label{eqn:potential}
P=\sum_{v:\,d_v\geq3}(d_v-2).
\end{equation}
One simple solution could be to simply delete $d_v-2$ edges at each heavy vertex. However, all these edges might have the same color which can incur a large additive error for that particular color. Instead, we provide an iterative procedure that halves the value of $P$ after each round and cuts at most 12 edges of any one color. Similarly to \Cut\, from the previous section, cutting an edge sets its value to zero and removes.

For each heavy vertex $v$ and each edge $e$ incident to $v$, let $L(v,e)$ denote the sequence of edges obtained by starting at $v$ along $e$ and continuing through vertices of degree two until we reach a degree 1 vertex or a heavy vertex, possibly $v$ itself. All these sequences are determined at the beginning of the round.

\begin{algorithm}
\caption{\DegCut$(G,p,F)$}\label{alg:degreduce}
\begin{algorithmic}[1]
\Require The current graph $G$, fractional assignment $p$, and set $F$ of edges already selected.
\State Set $b_c\gets 0$ for every color $c$.
\State Construct the sequences $L(v,e)$ defined above.
\For{each sequence $L(v,e)$ in any fixed order}
    \For{each edge $f$ in $L(v,e)$ in order}
        \If{$f$ has already been cut}
            \State \textbf{break}
        \EndIf
        \State Let $c$ be the color of $f$.
        \If{$b_c<12$}
            \State Cut $f$ and set $b_c\gets b_c+1$.
            \State \textbf{break}
        \EndIf
    \EndFor
\EndFor
\State \Return $\Reduce(G,p,F)$
\end{algorithmic}
\end{algorithm}

We can then prove the following:
\begin{lemma}\label{lem:halvedegree}
If $P$ and $P'$ are the values of Eqn.~\ref{eqn:potential} at the beginning and end of \DegCut, then $P'\leq P/2$.
\end{lemma}
\begin{proof}
Let $S$ be the set of colors cut twelve times during the round. The total number of sequences $L(v,e)$ is at most the sum of the degrees of the heavy vertices. Since $d_v\leq 3(d_v-2)$ for heavy vertices, this sum is at most $3P$. Thus, $12|S|\leq 3P$, or $|S|\leq P/4$.

Let $B$ be the set of heavy vertices at the beginning of \DegCut. After performing all cuts but before applying the last \Reduce, consider any remaining edge $f$ in a connected component containing a vertex of $B$. Take a shortest path from $B$ to either endpoint of $f$ and append $f$ to it. All internal vertices of this path have degree two at the beginning of the round.  Thus, the path is an uncut prefix of some $L(v,e)$. This means that the algorithm must have scanned $f$ without cutting it, implying that its color belongs to $S$.

Since \Reduce\ does not increase degrees or merge connected components, every edge in a component containing a heavy vertex after \Reduce\ also has a color in $S$. Let $D$ be the set of edges in these components and $a$ the number of their vertices of degree at least two. By Fact~\ref{fact:rankcount}, $|D|\leq a+|S|$, since vertices of degree one cannot be tight. The total sum of vertex degrees in these components is $2 |D|$, which is $\geq 2a + P'$. Combining these two inequalities with $|S| \leq P/4$ gives
\begin{equation}
 P'\leq 2|D|-2a\leq 2|S|\leq P/2.
\end{equation}
\end{proof}

Finally, we present the full algorithm and the proof of Theorem~\ref{thm:matroids}.
\begin{proof}[Proof of Theorem~\ref{thm:matroids}]
The main algorithm is as follows.  First, we apply \Reduce. So long as $P>0$, we perform \DegCut. Since $P\leq 2N$ initially, Lemma~\ref{lem:halvedegree} gives $P=0$ after $O(\log N)$ rounds of \DegCut. Since $P = 0$ all vertices have degree at most 2.  Set $b_v$ to be the rank of the incident vertices at $v$ and note that the remaining edges have values strictly between 0 and 1 and thus are nonloop.

Then, apply the algorithm in Theorem~\ref{thm:bipartite} once to the remaining assignment, omitting this step if no edges remain. Add back the edges in $F$.  By the splitting and contraction rules, adding back $F$ gives a common independent set of the original matroids. No color gains weight, and each loses at most twelve units per round and $O(\log N)$ in the final rounding.

Now, we must argue that only a polynomial number of calls to the rank oracle plus additional polynomial time overhead is needed.  Let us first analyze \Reduce.  Note that we can minimize $r(T)-z(T)$ (which is submodular) at each vertex by using submodular function minimization~\cite{schrijver00}.  Thus in a polynomial number of rank oracle queries, we can find an extreme point using the methods of~\cite{gls93}. Additionally, we need to show that constructing a nonempty and proper tight set of some set $S$ is efficient in \Reduce.  This can again done by minimizing $r(T)-z(T)$ for $T \subset S$ with additional constraints that at least one edge is in $T$ and at least one edge is in $S \setminus T$.  There are at most $N^2$ pairs of edges we can impose this constraint on, so this takes a polynomial number of queries.  Finally the total number of splits we need to implement is at most $N$ and computing ranks in contracted matroids require 2 oracle queries since $r_{\mathcal{M}/S}(T) = r(T \cup S) - r(S)$.  Thus, only polynomial number of rank oracle queries are needed.

Finally, the bit lengths of the fractional assignments remain polynomially bounded. There are polynomial in $N$ extreme point computations. During each one, Cramer's rule shows that the bit length of a common denominator is increased by at most the bit length of a determinant of the constraint matrix, which is polynomial in the input size.  Thus, the runtime is also polynomial.
\end{proof}

\section*{Acknowledgments}

We thank Leonard Schulman for helpful discussions.  Part of the work was done while B.K. was visiting Caltech in the fall of 2026.  Interactions with ChatGPT 5.6 and 6 helped us recognize a connection to the fair independent set problem and subsequent application of our result to matroid intersection. ChatGPT 6 was also used for light editorial purposes and to search the literature.  All other contributions were by the authors. S.B. was supported by the Walter Burke Institute for Theoretical Physics at Caltech and by the Institute for Quantum Information and Matter, an NSF Physics Frontiers Center (NSF Grant PHY-2317110). B.K. was supported in part by a Craves Family Professorship.  M.V. was supported in part by a McBride Professorship.

\begingroup
\small
\bibliographystyle{alpha}
\bibliography{main}
\endgroup

\appendix
\section{When a color occurs several times on a cycle}\label{app:repeated}

In Section~\ref{sec:matchround} the edges of a given color may occur anywhere in a cycle. We give the version of Lemma~\ref{thm:fair} used there. We include an upper bound on the selected weight, which also follows from the way \ChainLog\ performs its \Cut\ and \Fix\ operations.

\begin{lemma}\label{lem:repeated}
Let $G$ be a disjoint union of even cycles on the $N$ vertices. Each vertex $v$ has a color and a weight $w(v)\in[0,1]$. There is no restriction on the number of vertices of a color in a cycle. In deterministic polynomial time we can find an independent set $I$ such that, for each color $c$,
\begin{equation}
    0\leq \frac12\sum_{v\in V_c}w(v) -\sum_{v\in I\cap V_c}w(v)\leq O(\log N).
\end{equation}
\end{lemma}

\begin{proof}
We use the notation of Section~\ref{sec:fair}. Suppose, for example, that a path $A$ has three red vertices, two in $X_A$ and one in $Y_A$. Increasing $\lambda_A$ by $t$ increases the values at the first two vertices by $t$ each and decreases the value at the third by $t$. Thus, in forming the matrix for a \Fix\ we must add the weights of the first two vertices and subtract that of the third. In general, replace~\eqref{eq:matrix} by
\begin{equation}
    B(c,A)=\sum_{v\in X_A\cap V_c}w(v) -\sum_{v\in Y_A\cap V_c}w(v).
\end{equation}
The change in $W_c$ is again $t\sum_A B(c,A)\delta_A$, so the same \Fix\ operation preserves all the $W_c$'s.

The two sums may cancel even when $A$ contains several vertices of color $c$. We only need the implication that $B(c,A)\ne0$ guarantees the presence of color $c$ in $A$. Perform \Fix\ operations until the columns of $B$ are linearly independent. Fact~\ref{fact1} now assigns distinct colors to the remaining cycles as before. In each cycle , we \Cut\ any one vertex of the assigned color.

Measure a path $P$ by its number $|P|$ of vertices, counting all occurrences of a color. In each round,  process the paths in nonincreasing order of $|P|$. Use the two scans of Algorithm~\ref{alg:ChainLog}, with the same limit of eight cuts per color. Then perform \Fix\ operations until the columns of $B$ are linearly independent.

With $\Phi=\sum_P |P|^2$, we check the estimate for the middle pieces in Lemma~\ref{chainlog}.

Let $\mathcal M'$ consist of the middle pieces that remain active after the operations \Fix\. By Fact~\ref{fact1} we can assign a distinct color to each of these pieces. For each such piece $P'$, choose one occurrence of its assigned color in $P'$. The scan passed over that vertex, so eight cuts of its color had already been made in this round. Each was made on a path of at least $|P'|$ vertices at the start of the round. We count these eight cuts just once for $P'$, however, often its color occurs in $P'$. No other piece is assigned the same color and each original path is cut at most twice. Hence
\begin{equation}
    8\sum_{P'\in\mathcal M'}|P'|^2\leq 2\Phi .
\end{equation}
The left and right pieces still contribute at most $\Phi/2$ together, since each has at most half the vertices of its original path. Thus, the new value of $\Phi$ is at most $3\Phi/4$.

Initially $\Phi\leq N^2$ and $\Phi\geq1$ while an active path remains. Thus, there are $O(\log N)$ rounds. As in Section~\ref{sec:fair}, the vertices of value one form an independent set. Each color is cut at most once initially and at most eight times per round. Each \Cut\ decreases $W_c$ for its color by at most one, and every \Fix\ preserves all color sums. This gives both inequalities. Since each entry in $B$ is a signed sum of at most $N$ input weights, the bit length argument in Section~\ref{sec:fair} still applies.
\end{proof}

\section{Polynomial time algorithm for $O(1)$ error decision problem}\label{app:decalg}
For arbitrary requirements, can we decide in polynomial time whether all the requirements can be met or some requirement must fall short by at least three? We show that we can do so simply by testing the feasibility of $\LP(M,C)$.

\begin{theorem}\label{thm:gap}
Suppose that either $C$ is attainable or, for every matrix $M'$ isomorphic to $M$, there are $u$ and $k$ for which $L_u(M'_k)\leq C_{uk}-3$. We can decide in deterministic polynomial time which of the two holds.
\end{theorem}

We first give a weighted version of the path splitting result of Alishahi and Meunier~\cite{alishahi17}.

\begin{lemma}\label{lem:weightedpath}
Let $G$ be a disjoint union of paths with colored vertices of weights in $[0,1]$. There is an independent set $I$ such that
\begin{equation}
    0\leq \frac12\sum_{v\in V_c}w(v) -\sum_{v\in I\cap V_c}w(v)\leq 1 \qquad\text{for every color }c.
\end{equation}
\end{lemma}
\begin{proof}[Proof sketch]
Delete vertices of weight zero and join the remaining paths end to end. In~\cite[proof of Theorem~1]{alishahi17}, replace counts by weights in the definition of $J(x)$ and the corresponding sign rule.  The rest of the proof goes essentially unchanged. 
\end{proof}

\begin{proof}[Proof sketch of Theorem~\ref{thm:gap}]
We test the feasibility of $\LP(M,C)$. If the LP is infeasible, $C$ is unattainable. Otherwise, we show that there exists an assignment achieving error $\leq 3$.  This is sufficient to provide an algorithm for the theorem.

Let $x$ be an extreme point of $\LP(M,C)$. As in Section~\ref{sec:reduction}, construct a bipartite graph $G_j$ for each row $j$, drawing an edge $e_{jik}$ between $i\in A_j$ and $k\in B_j$ whenever $0<x_{jik}<1$. Give this edge color $(u_{ji},k)$ and weight $w_{ji}$. Let $G$ be the disjoint union of the $G_j$.

We first show that we can make $G$ a forest by deleting at most one edge of each color.  Consider the coefficient matrix of Eqn.~\eqref{eq:lp} restricted to the fractional variables. Let $A$ correspond to the two families of equality constraints and let $B$ correspond to the fourth requirement at equality. Thus, $A$ is the vertex-edge incidence matrix of $G$, and each row of $B$ contains the weights of the edges of a particular color and is zero elsewhere.

By the extremality of $x$, the columns of
\begin{equation}
    H=\begin{pmatrix} A\\ B \end{pmatrix}
\end{equation}
are linearly independent, since otherwise we could perturb the fractional variables slightly in both directions while preserving feasibility.

Choose a nonsingular square submatrix of $H$ containing all its columns. While this submatrix contains a row of $B$, expand its determinant with respect to that row. Some entry and its cofactor must be nonzero if the matrix is nonsingular. Delete the corresponding row and column, which preserves nonsingularity, and set the corresponding variable to zero.  Repeat this procedure until there are no more rows of $B$ left.

This deletes at most one edge of each color. The remaining columns are linearly independent on the rows of $A$, so the remaining graph must be a forest. Note that the alternating sum of the incidence columns of any cycle would be zero.

Let $\bar{x}$ be obtained from $x$ by setting the variables corresponding to the deleted edges to zero and leaving all other variables unchanged. Each deleted edge incurs a loss of $w_{ji}x_{jik}<1$ in its color. Set $y_{jik}=\lfloor Q\bar{x}_{jik}\rfloor$, choosing a power of two $Q\geq 2$ sufficiently large that the additional loss of at most $m/Q$ leaves the shortfall in $y/Q$ strictly below one per color.

We now successively halve the capacity $q$, starting with $q=Q$, as in Section~\ref{sec:reduction}. The key difference is that we do not run \FillDeficit\ at each round, but only apply it once at the end.  In particular, we allow deficits during all other rounds, and only enforce that 
\begin{equation}
    \sum_k y_{jik}\leq qa_{ji}
    \qquad\text{and}\qquad
    \sum_i y_{jik}\leq q.
\end{equation}
By postponing \FillDeficit\, we prevent the potential creation of additional odd edges at each round, which may create loops, therefore violating the forest property.

For each vertex, consider its incident edges and pair them arbitrarily, leaving one unpaired if the degree is odd. A sequence of pairings of a particular type form a path graph.  So, this provides a natural decomposition of the forest into edge-disjoint paths.  After taking the dual of these path graphs, apply Lemma~\ref{lem:weightedpath} to all the paths together and round up precisely the selected entries in~\eqref{eq:halve}.

If sum of the assignments around a vertex was $S$, then after the rounding and dividing by 2, each sum becomes at most $\lceil S/2\rceil$, preserving the upper bounds.

Now, we show that the accumulated error is a constant.  By Lemma~\ref{lem:weightedpath}, each color retains at least half its previous weight minus one at every halving. Since each round of halving also halves the accumulated error, the final error in each requirement is less than
\begin{equation}
    1+\left(1+\frac12+\cdots+\frac2Q\right)<3.
\end{equation}
Here, the first term accounts for breaking cycles and flooring, and the remaining terms account for the successive halvings.  Finally, applying \FillDeficit\ restores the assignment equalities.
\end{proof}

\end{document}